\documentclass[
  reprint,
  aps,
  prd,
  superscriptaddress,
  nofootinbib,
  floatfix
]{revtex4-2}

\usepackage{amsmath,amssymb,amsfonts}
\usepackage{mathtools} 
\usepackage{graphicx}
\usepackage{bm}
\usepackage{physics}
\usepackage{color}
\usepackage{slashed}
\usepackage{enumitem}
\usepackage{algorithm}
\usepackage{algpseudocode}
\usepackage{matlab-prettifier}
\usepackage{amsthm}
\usepackage{array}
\usepackage[normalem]{ulem}

\usepackage{tabularx}
\usepackage{siunitx}
\usepackage{booktabs}

\usepackage{multirow}
\usepackage{glossaries}

\usepackage[colorlinks = true,
            linkcolor = blue,
            urlcolor  = blue,
            citecolor = blue,
            anchorcolor = blue]{hyperref}
\usepackage{comment}

\usepackage[capitalise]{cleveref}

\usepackage[most]{tcolorbox} 
\newtcolorbox{sectionplan}{
    colback=gray!10,
    colframe=gray!50,
    arc=5pt,
    boxrule=0.5pt,
    left=5pt,
    right=5pt,
    top=2pt,
    bottom=2pt,
    fonttitle=\bfseries,
    title=Section Plan,
    breakable, 
    before=\vspace{5pt}, 
    after=\vspace{5pt}   
}

\newcommand{\FEW}{\textsc{FEW}}

\makeatletter
\newcommand*{\rom}[1]{\expandafter\@slowromancap\romannumeral #1@}
\makeatother

\usepackage{orcidlink}

\begin{document} 

\title{Analysis of harmonic mode content in eccentric extreme-mass-ratio-inspiral waveform models}

\author{Brian Sheridan \orcidlink{0009-0000-1314-6795}}
\affiliation{Nottingham Centre of Gravity \& School of Mathematical Sciences, University of Nottingham, University Park, Nottingham, NG7 2RD, United Kingdom}
\email{Brian.Sheridan@nottingham.ac.uk}

\author{Zachary Nasipak \orcidlink{0000-0002-5109-9704}}
\affiliation{School of Mathematical Sciences and STAG Research Centre, University of Southampton, Southampton SO17 1BJ, United Kingdom} 

\date{\today}

\begin{abstract}
Future space-based millihertz gravitational wave detectors are expected to observe the eccentric inspirals of stellar-mass compact objects into spinning massive black holes. Due to their complicated dynamics, these extreme-mass-ratio inspirals (EMRIs) produce months- to years-long signals with rich harmonic content. Frontier models, such as those within the \textsc{FastEMRIWaveforms} (FEW) framework, rapidly generate EMRI waveforms as sums over finite sets of smoothly varying modes. The current FEW \texttt{FastKerrEccentricEquatorialFlux} model includes a set of $6{,}993$ precomputed modes, but even this set fails to resolve Gibbs ringing in highly eccentric inspirals due to missing high-frequency content. We introduce a quantitative test of whether a mode set is \emph{sufficient} at a given point in the waveform parameter space and use it to construct a new mode set that provides mismatches $\lesssim 10^{-5}$ for a flat (white-noise) power spectral density (PSD) and satisfies the indistinguishability criterion with the LISA PSD for sources at luminosity distances $\gtrsim 0.25\,\mathrm{Gpc}$. The resulting set contains $11{,}206$ modes with spherical multipoles $l \leq 24$ and radial harmonics $-157 \leq n \leq 183$, and sufficiently covers $>99.99\%$ of the considered parameter space, compared to $91.6\%$ (flat PSD) and $96.7\%$ (LISA PSD) for the current set. Waveforms from the current set differ from the new ones by mismatches up to $\sim 0.3$ at $e_0 \gtrsim 0.75$ and underestimate the signal-to-noise ratio by up to $\sim 30\%$. The new set remains insufficient only in a small region of near-extremal prograde spins, small separations, massive primaries, and high eccentricities ($a \gtrsim 0.95$, $p_0 \lesssim 10$, $m_1 \gtrsim 3\times 10^6\,M_\odot$, $e_0 \gtrsim 0.75$).
\end{abstract} 

\maketitle


\section{Introduction}
\label{sec:introduction}
The LIGO-Virgo-KAGRA (LVK) collaboration now regularly detects gravitational waves to infer the properties of black holes and neutron stars \cite{abbott2016observation, LIGOScientific:2014pky, VIRGO:2014yos, KAGRA:2018plz, KAGRA:2021vkt}. The LVK detectors are most sensitive to gravitational wave frequencies of $\sim 10^{0}$--$10^{2} \, \mathrm{Hz}$, which are primarily sourced by stellar-mass compact object binaries in the late inspiral and merger, but future space-based detectors, such as the Laser Interferometer Space Antenna (LISA) \cite{LISA:2017pwj, LISA:2024hlh, LISA:2022yao, Babak:2017tow}, TianQin \cite{TianQin:2015yph, TianQin:2020hid}, and Taiji \cite{Hu:2017mde, Ruan:2018tsw}, will open a new band of the gravitational wave spectrum, ranging from $10^{-4}$--$10^{-1} \, \mathrm{Hz}$, thus unveiling sources inaccessible to ground-based instruments. Among the most anticipated millihertz sources are extreme-mass-ratio inspirals (EMRIs), in which a stellar-mass compact object ($m_2 \sim 10^{1}$--$10^{2}\, M_{\odot}$) inspirals into a massive black hole ($m_1 \sim 10^{5}$--$10^{7}\, M_{\odot}$). Due to their small mass ratio $\varepsilon = m_2/m_1 \sim 10^{-6}$--$10^{-3}$, the secondary completes $\sim 10^{3}$--$10^{6}$ orbital cycles over the observable inspiral, sampling the strong-field geometry of the primary over months to years \cite{Babak:2017tow}. EMRIs are expected to be eccentric and highly precessing, producing gravitational wave signals that are long-lived and rich in harmonic structure. This wealth of cycles and harmonic content makes EMRIs powerful probes of strong-field gravity, massive black hole properties, and the dynamics of galactic nuclei \cite{Berry:2019wgg, Maselli:2021men, Gourgoulhon:2019iyu, Duque:2025yfm}. Detecting these systems and inferring their properties without bias requires precise waveform models \cite{Babak:2017tow, Barack:2003fp, Hinderer:2008dm}, but the same features that make EMRI signals powerful scientific probes also make them challenging to model.

EMRIs are most accurately modeled using gravitational self-force theory, which expands Einstein's equations in powers of $\varepsilon$ to compute the dynamics and resulting gravitational wave signal of a binary \cite{Pound:2021qin, Barack:2009ux, Barack:2018yvs}. To maintain accuracy over the long inspiral, multiscale self-force theory further exploits the separation between the orbital timescale and the much longer radiation-reaction timescale, expanding in both the mass ratio and these dynamical periods \cite{Hinderer:2008dm, Barack:2018yvs, hughes2021adiabatic, fujita2020extreme}.\footnote{Truncating this multiscale expansion at leading, adiabatic order yields a zeroth-order post-adiabatic (0PA) model, in which the orbit evolves through a sequence of frequencies which map to those of Kerr geodesics and are driven by orbit-averaged radiation-reaction fluxes. To date, the most extensive EMRI models are 0PA models.}

The \textsc{FastEMRIWaveforms} (FEW) package \cite{katz2021fast, chapman2025efficient, Chua:2020stf, Speri:2023jte, FastEMRIWaveforms_v2_2_1_post1} implements this framework to rapidly generate EMRI waveforms across the parameter space. The multiscale structure of the problem motivates an offline/online architecture. The slowly varying quantities (e.g.,  waveform amplitudes and radiation-reaction forces that drive the inspiral)---which are expensive to calculate---are precomputed and stored on numerical grids offline. The waveform is then assembled online by interpolating these data, evolving the trajectory, and summing the resulting harmonic modes, with GPU acceleration used to sum and upsample the waveform in the time or frequency domains. FEW's most extensive model produces waveforms for eccentric, non-precessing (equatorial) EMRIs with rapidly rotating massive black holes. It is accurate to adiabatic (0PA) order, meaning it produces $\mathcal{O}(\varepsilon)$ relative phase errors (which translate to $\mathcal{O}(1)$ absolute phase errors).

At the heart of this construction, the gravitational wave strain is expressed as a sum over harmonic ``voices,'' or modes \cite{hughes2021adiabatic, Drasco:2005kz, fujita2009efficient}. In the source frame of the binary, the complex strain $h = h_+ - i h_\times$ takes the mode-decomposed form
\begin{align}\label{eq:waveform_eq}
    h(t) = \frac{\mu}{d_L} \sum_{lmkn} \mathcal{A}_{lmkn}(t)\,
    \prescript{}{-2}{Y}_{lm}(\theta, \phi)\, e^{-i\Phi_{mkn}(t)},
\end{align}
where $\mu = m_1 m_2 /(m_1+m_2)$ is the reduced mass; $\prescript{}{-2}{Y}_{lm}$ are the spin-weighted spherical harmonics; $\mathcal{A}_{lmkn}$ are slowly varying complex amplitudes; $\Phi_{mkn} = m \Phi_{\phi} + k \Phi_{\theta} + n \Phi_{r}$ are the fast-evolving phases associated with the azimuthal, polar, and radial motion of the small body; $d_L$ is the luminosity distance to the observer; and $(\theta,\phi)$ the observer's angular position. The sum over the harmonic indices $(l,m,k,n)$ is formally infinite, but the magnitude of each term decays exponentially as each mode index approaches $\pm \infty$. Consequently, waveform models in FEW only include a finite set of (pre-computed) mode amplitudes. Because the relative importance of the modes varies across the parameter space, neglecting modes that are not included in the model degrades the waveform accuracy by differing amounts in in different parameter regions. Previous works have already demonstrated the importance of including higher-order modes beyond the dominant $(l,\vert m \vert) = (2,2)$ harmonic, both for EMRIs \cite{chapman2025efficient, Khalvati:2024tzz, Khalvati:2025znb} and for comparable-mass LVK sources \cite{morras2025improved, morras2026post}. In this work, we investigate what higher-order mode content is required to accurately model eccentric EMRIs.

\begin{figure}[tbp]
  \includegraphics[width=0.93\linewidth]{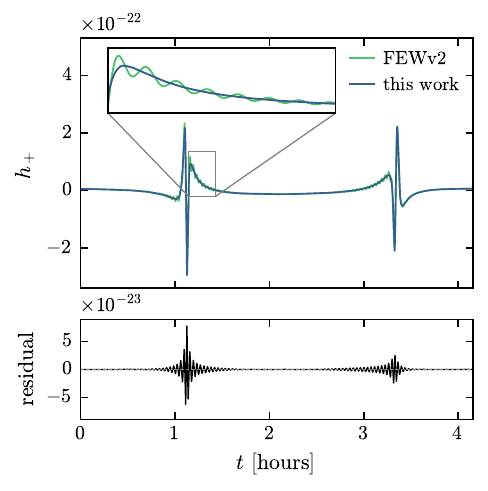}
  \caption{The strain $h_+$ for an inspiral with initial conditions $(m_1, m_2, a, p_0, e_0) = (10^6\,M_\odot, 10\,M_\odot, 0.9, 10.77, 0.85)$ and source frame extrinsic parameters $(d_L, \theta, \phi) = (1\,\mathrm{Gpc}, \pi/3, 0)$. (See Sec.~\ref{sec:few-eccentric-equatorial} for parameter definitions.) The waveform is built from the current FEW mode bounds of Eq.~\eqref{eq:mode_bound_current} in light green and from an extended mode set presented in Sec.~\ref{sec:extended-modal-space} ($2 \leq l \leq 24$, $-157 \leq n \leq 183$) in dark blue. The residual difference between the two models is plotted in the lower panel. The current bounds lead to high-frequency Gibbs ringing due to missing mode content, while the extended mode set resolves this behavior. }
  \label{fig:gibbs-ringing}
\end{figure}

The mode bounds currently implemented in FEW have been chosen to be broadly generous but without a systematic analysis of whether they suffice across the EMRI parameter space. In particular, the current eccentric FEW model \cite{chapman2025efficient}, \texttt{FastKerrEccentricEquatorialFlux}, includes modes within the bounds
\begin{equation}\label{eq:mode_bound_current}
\begin{alignedat}{2}
2 &\leq \; l          \leq 10, & \quad
0 &\leq |m|             \leq l, & \quad
0 &\leq \vert n \vert \leq 55,
\end{alignedat}
\end{equation}
and $k=0$, since all polar $k\neq 0$ modes vanish in the equatorial limit.
The truncated $n$-mode content leads to visible Gibbs ringing in high-eccentricity gravitational wave signals, as seen in Fig.~\ref{fig:gibbs-ringing} for a system with masses $(m_1, m_2) = (10^6\,M_\odot, 10\,M_\odot)$ and initial eccentricity $e_0 = 0.85$, indicating that the model does not capture all of the non-negligible mode power needed to reconstruct the signal at high eccentricities. This degrades the model's accuracy and could bias parameter inference.\footnote{We note that, for EMRIs, different modes oscillate with different frequencies and thus are expected to be orthogonal to one another in the signal space. Therefore, neglecting mode content may ``bias'' parameters by broadening posteriors due to neglected signal power without actually shifting posterior peaks from the ``true'' parameter values. However the interplay of parameter bias and mode content requires further study. This is discussed further in Sec.~\ref{sec:limitations.snr}.}

This work focuses on improving the mode content used within the current FEW eccentric equatorial model, as well as establishing a procedure for determining the mode content of future models. To do this, we adopt two concrete accuracy criteria. First, the modeled mode set should achieve a mismatch of $\sim 10^{-5}$ against a reference waveform that includes all measurable modes. Second, the mode set should not bias parameter inference for EMRIs at luminosity distances $\gtrsim 0.25\, \mathrm{Gpc}$.\footnote{Ideal EMRI sources, often referred to as ``golden'' EMRIs, typically possess luminosity distances $\mathcal{O}(1)$~Gpc.} We construct a mode set that meets these targets over a large domain of the modeled parameter space. We also determine how this new mode set impacts the accuracy of the waveform model across the domain.


The remainder of this paper is organized as follows. In Sec.~\ref{sec:few-eccentric-equatorial}, we review the \texttt{FastKerrEccentricEquatorialFlux} model, its current mode bounds, and FEW's mode-selection algorithm, and we define what it means for a mode set to be \emph{sufficient}. In Sec.~\ref{sec:understanding-mode-selection}, we introduce a test of sufficiency and apply it to the current mode set, identifying where its $l$- and $n$-truncation limits most restrict the model. In Sec.~\ref{sec:extended-modal-space}, we compute an extended set of modes and down-select from it a new mode set, using two accuracy targets: a mode-selection threshold $\kappa = 10^{-5}$ for a flat power spectral density (PSD) and a minimum luminosity distance $d_L^{\min} = 0.25$~Gpc for the LISA PSD. Section~\ref{sec:parameter-sweep-results} assesses the parameter-space coverage of the new mode set, compares waveforms built from the new and current mode sets through their mismatches and signal-to-noise ratios, and analyzes the remaining region of insufficient mode content. In Sec.~\ref{sec:limitations}, we discuss the main systematics of our analysis, namely the truncation of the mode set, the restricted parameter domain, the amplitude-grid density, the SNR estimate, and the trajectory grid. Section~\ref{sec:conclusions} summarizes our findings, recommends the new mode set for EMRI waveform generation, and outlines future directions.




\section{FEW eccentric equatorial model: mode content and selection}
\label{sec:few-eccentric-equatorial}

In this work we focus on the FEW model \texttt{FastKerrEccentricEquatorialFlux}. This model generates waveforms for a binary with a non-spinning secondary compact object of mass $m_2$ on an eccentric inspiral into a primary massive black hole of mass $m_1$ and (dimensionless) spin $\chi_1 = a$.\footnote{At adiabatic order the masses and spins of the binary components do not evolve, so there is no distinction between defining the initial or final masses and spins of the two bodies.} The initial conditions of the orbit are specified in terms of its semi-latus rectum $p$ and orbital eccentricity $e$. The model can be evaluated in the domain
\begin{align}
    p_\mathrm{min}(a, e) &\leq p \leq 200,
    \\
    0 &\leq e \leq e_\mathrm{max}(a,p),
    \\
    0 &\leq |a| \leq 0.999,
\end{align}
where $p_\mathrm{min}(a, e)$ and $e_\mathrm{max}(a,p)$ are given in Ref.~\cite{chapman2025efficient}. The lower bound $p_\mathrm{min}(a,e)$ is primarily set by the separatrix $p_\mathrm{sep}(a,e)$, which is the last stable orbit separating plunging from non-plunging geodesics in Kerr spacetime \cite{Stein:2019buj}. The upper eccentricity bound satisfies $e_\mathrm{max}(a,p) \leq 0.9$, with the maximum eccentricity tapering down to $e=0.25$ as $a\rightarrow 0.999$ and $p \rightarrow p_\mathrm{min}(a,e)$. While the model can be run at higher eccentricities and spins, its recommended domain is $e \leq 0.8$ and $a \leq 0.998$, since errors grow near the edges of the parameter space.

\texttt{FastKerrEccentricEquatorialFlux} is built from two submodules. The first, \texttt{KerrEccEqFlux}, evolves the inspiral, producing the orbital parameters $p(t)$ and $e(t)$ and the phases $\Phi_{r,\theta,\phi}(t)$ that enter Eq.~\eqref{eq:waveform_eq}. The second, \texttt{AmpInterpKerrEccEq}, evaluates the amplitudes $\mathcal{A}_{lmkn}(t)$ along this trajectory for every mode within the bounds of Eq.~\eqref{eq:mode_bound_current}. It does so by interpolating amplitudes precomputed on a grid in $(a,p,e)$ and evaluating them at the sampled $p(t)$ and $e(t)$. Only the $m \geq 0$ amplitudes are stored; $m<0$ modes are included via the symmetry
\begin{equation}\label{eq:conj_symmetry}
    \mathcal{A}_{l,-m,-k,-n}=(-1)^{l+k}\mathcal{A}^*_{l,m,k,n} \;,
\end{equation}
where $f^*$ is the complex conjugate of $f$.

Not every mode in the model contributes appreciably to the waveform. FEW therefore applies a mode-selection step before evaluating the mode-sum, discarding modes whose combined contribution is negligible, thereby speeding up the waveform summation \cite{katz2021fast, chapman2025efficient}. To rank the modes, the individual mode powers are first calculated as
\begin{align}
    H_{lmkn}(t; \theta, \phi) = \;&|\mathcal{A}_{l,m,k,n}(t) \prescript{}{-2}{Y}_{l,m}(\theta, \phi)|^2 \notag \\
    &+ |\mathcal{A}^*_{l,m,k,n}(t) \prescript{}{-2}{Y}_{l,-m}(\theta, \phi)|^2, \label{eq:mode_raw_power}
\end{align}
where the second term accounts for the $m<0$ modes via Eq.~\eqref{eq:conj_symmetry}.
FEW then assigns each mode a noise-weighted integrated power
\begin{align}\label{eq:mode_power}
    P_{lmkn}(\theta, \phi) = \int_0^T dt \, \frac{H_{lmkn}(t; \theta, \phi)}{S_{\rm PSD}(f_{mkn}(t))},
\end{align}
where $2\pi f_{mkn} = d\Phi_{mkn}/dt$ is the instantaneous frequency of the mode, $T$ is the duration of the signal, and $S_{\rm PSD}$ is the one-sided PSD of the detector noise. By default FEW uses a flat PSD, indicative of white noise. Alternatively, the user can supply FEW with the LISA PSD, which instead weights each mode by the LISA sensitivity at each frequency \cite{Robson:2018ifk, Cornish:2017vip, Babak:2017tow, LISA:2024hlh}.

FEW's selection rule then keeps the smallest set of highest-power modes that together capture a fraction $(1-\kappa)^2$ of the total power, where $\kappa$ is a user-specified mode-selection threshold. Ordering the powers of the $N$ modes in the model from greatest to least, $P_{(1)} \geq P_{(2)} \geq \cdots \geq P_{(N)}$, FEW retains the first $N_\kappa$ modes, with
\begin{align}\label{eq:mode_selection}
    N_\kappa = \min\left\{ j \;:\; \sum_{i=1}^{j} P_{(i)} \geq (1-\kappa)^2 \sum_{i=1}^{N} P_{(i)} \right\}.
\end{align}
By default, $\kappa = 10^{-5}$. In App.~\ref{app:relating-the-waveform}, we show that $\kappa$ is approximately the mismatch between the mode-filtered waveform and the waveform constructed from all $N$ modes. Consequently, if the model contains every mode that contributes appreciably to the waveform, $\kappa$ also serves as a proxy for the mismatch between the generated waveform and the ``true'' waveform with complete mode content.

This proxy, however, relies on the model's mode content being sufficient. Mode selection operates only on the $N$ modes already contained in the model, and any mode outside the bounds in Eq.~\eqref{eq:mode_bound_current} is excluded regardless of $\kappa$. The generated waveform therefore differs from the true waveform for two reasons: modes discarded by mode selection, whose impact is controlled by $\kappa$, and modes excluded by the model bounds, whose impact is not quantified within the model.

Because $P_{lmkn}$ depends on the source parameters and the viewing angles $(\theta,\phi)$, which modes matter varies across the intrinsic and extrinsic parameter space and cannot be known in advance. For this reason, the bounds in Eq.~\eqref{eq:mode_bound_current} are chosen generously, requiring \texttt{AmpInterpKerrEccEq} to store amplitudes for 6,993 modes, which we denote $\cal S_{\rm old}$, or roughly 5.1\,GB of data. Nevertheless, as Fig.~\ref{fig:gibbs-ringing} demonstrates, these bounds do not capture all significant mode content, therefore impacting waveform fidelity. When there is insufficient mode content, the excluded modes rather than $\kappa$ dominate the error, and $\kappa$ no longer reflects the mismatch with the ``true'' waveform.

We therefore say that a model's mode content is \emph{sufficient} at some threshold $\kappa$ when its mode bounds are wide enough that $\kappa$, rather than the truncation of the mode-sum, is the limiting source of error. In the following section, we introduce a practical test of sufficiency and use it to identify the regions of parameter space where the current FEW model satisfies this criterion. We then assess how mode content affects the accuracy of the model across the parameter domain.


\section{Understanding mode selection}
\label{sec:understanding-mode-selection}

Since the subset of selected modes is dictated by the orbital parameters of a given trajectory, mode selection is intrinsically a function of the parameter space. The space of $(l,m)$ modes describes spherical harmonic excitations and is a measure of the angular structure of the gravitational wave emission. The $n$-harmonics are excited by the (eccentric) radial motion of the orbit, so all $n \neq 0$ modes vanish for circular inspirals. For equatorial orbits the polar index---which is excited by the polar motion---is zero ($k=0$).

\begin{figure}[tbp]
  \includegraphics[width=0.93\columnwidth]{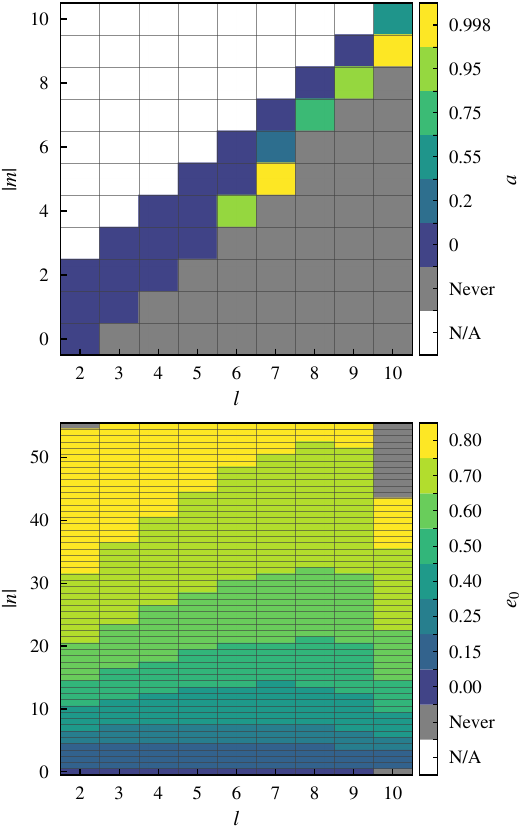}
  \caption{Variation of the selected mode content as primary spin, $a$, or initial eccentricity, $e_0$, are increased. The top panel sweeps over prograde spins at fixed $e_0=0.25$, while the bottom panel varies initial eccentricity at fixed $a=0.65$. We keep fixed $(m_1, m_2, \delta p_{\rm sep}) = (10^6\,M_\odot, 10\,M_\odot, 4.05)$, 
  where $\delta p_{\rm sep}$ is the offset of $p_0$ from the separatrix (Sec.~\ref{sec:understanding-mode-selection}), and source frame extrinsic parameters $(\theta, \phi) = (19\pi/40, \pi/2)$. We assume a flat PSD with threshold $\kappa=10^{-5}$.}
  \label{fig:CurrentModalSpaceVaryParameters}
\end{figure}

To understand where the current mode bounds of Eq.~\eqref{eq:mode_bound_current} are sufficient, we first analyze which modes are included by FEW's selection algorithm as we move across parameter space. In Fig.~\ref{fig:CurrentModalSpaceVaryParameters} we plot the selected modes for various values of spin $a$ (top panel) and initial eccentricity $e_0$ (bottom panel), while keeping all other trajectory parameters fixed. Fixing the mode-selection threshold at $\kappa = 10^{-5}$, we observe (in the top panel) that increasing spin extends the range of selected $(l,m)$ modes. This selection primarily grows along the main $l = \vert m \vert$ diagonal but broadens across higher $l - \vert m \vert$ bands as we increase the spin, requiring more harmonics to accurately resolve beaming of the gravitational radiation for orbits deep in the strong field of more rapidly spinning massive black holes. For $a \gtrsim 0.55$, we find that many systems---typically those with small initial semi-latus rectum $p_0$---select all $l$-modes up to $l_{\rm max}=10$, indicating that higher spin systems actually require $l$-modes beyond $l_{\rm max}$. Meanwhile, $(l,m)$ combinations with high $l - \vert m \vert$ are never included, indicating their weak influence for equatorial orbits.

We also find (in the bottom panel of Fig.~\ref{fig:CurrentModalSpaceVaryParameters}) that increasing $e_0$ rapidly extends the number of $n$-modes selected. For $e_0 \gtrsim 0.7$, we find that most systems select modes up to $n_{\rm max}=55$, once again indicating that high-eccentricity systems require radial harmonics beyond this upper limit. Interestingly, the maximum radial harmonic selected varies with $l$, with the number of $n$-modes peaking around the $l=7$ and $8$ modes.

Even when analyzing mode selection on just this subset of the parameter space, we find that the current FEW amplitude model does not include sufficient mode content for inspiral trajectories across the full model domain (for the default threshold $\kappa=10^{-5}$). We see that the space of included modes increases continuously for increasing spin and initial eccentricity, suggesting continued growth beyond the current mode bounds for highly spinning and highly eccentric systems.


To gain more insight into which regions of parameter space are most limited by the current mode bounds, we sample the model across the parameter space, tracking the selected mode content for each inspiral trajectory. For each sample, we test whether the model's mode set is sufficient, i.e., whether it includes enough modes to reach the threshold $\kappa$ at that point in parameter space. However, we cannot determine this directly, since we do not know which modes beyond the model's bounds would be selected if they were available. Instead we employ the following boundary test. Let $\mathcal{S}_{\rm model}$ be the set of modes in the model and $\mathcal{S}_\kappa(\boldsymbol{\theta}) \subseteq \mathcal{S}_{\rm model}$ be the modes selected from it by Eq.~\eqref{eq:mode_selection} at parameters $\boldsymbol{\theta}$ with threshold $\kappa$. We then say that $\mathcal{S}_{\rm model}$ is \emph{sufficient}---meaning it has sufficient mode content---at $\boldsymbol{\theta}$ for threshold $\kappa$ if no selected mode lies on the boundary of $\mathcal{S}_{\rm model}$,
\begin{align}\label{eq:mode_selection_containment}
    \mathrm{Sufficient}(\mathcal{S}_\kappa&; \mathcal{S}_{\rm model}) \iff  \left( \max_{(l, m, k, n) \in \mathcal{S}_\kappa} l < l_{\max} \right) \notag \\
    & \;\land\; \forall (l, m), \; \left( \max_{(l, m, k, n) \in \mathcal{S}_\kappa} n < n_{\max}(l, m) \right) \notag \\
    & \;\land\; \forall (l, m), \; \left( \min_{(l, m, k, n) \in \mathcal{S}_\kappa} n > n_{\min}(l, m) \right),
\end{align}
where $l_{\max}$ is the largest $l$ in $\mathcal{S}_{\rm model}$, and $n_{\max}(l,m)$ and $n_{\min}(l,m)$ are the largest and smallest $n$ in $\mathcal{S}_{\rm model}$ for each $(l,m)$. For the current model, $l_{\max}=10$, $n_{\max}(l,m)=55$, and $n_{\min}(l,m)=-55$. If any selected mode reaches the boundary, then modes beyond it (e.g., $|n| > 55$) might also have been selected had they been available, and we call $\mathcal{S}_{\rm model}$ \emph{insufficient} at $\boldsymbol{\theta}$. 


We then apply this sufficiency test to the current FEW mode set over a subset of parameter space. For fixed masses $m_1=10^6 M_{\odot}$ and $m_2=10 M_{\odot}$, we vary $(a, e_0, \delta p_{\rm sep})$, where $\delta p_{\rm sep}$ is an offset from the separatrix, $p_{\mathrm{sep}}(a,e_0)$, and observe which modes are selected. As an initial exploration, we restrict the parameter range to
\begin{subequations} \label{eq:initial-exploratory-domain}
\begin{align}
    1.275 &\leq \delta p_{\rm sep} \leq 1.725,
    &
    0 &\leq e_0 \leq 0.8,
    \\
    0 &\leq |a| \leq 0.998,
    &
    1.2 &\leq \theta \leq 1.8,
\end{align}
\end{subequations}
where the initial distance value is drawn as $p_0 = p_{\mathrm{sep}}(a, e_0) + \delta p_{\rm sep} + 0.05$ (this includes a small semi-latus rectum buffer), and the azimuthal viewing angle is fixed at $\phi=\pi/2$. We focus on this region because we expect these highly eccentric, close-separation, edge-on signals to require the most extreme mode content. We take a uniform, random draw of $N=1{,}254$ parameter samples over the domain defined by these ranges. We then perform mode selection using a flat PSD at each point over a range of threshold values
\begin{equation}\label{eq:thresholds_list_old_mode_set}
\begin{split}
    \kappa = \{&10^{-6},\, 5\times 10^{-6},\, 10^{-5},\, 5\times 10^{-5},\, 10^{-4},\, \\
        &5\times 10^{-4},\, 10^{-3}, 5\times 10^{-3},\, 10^{-2},\, 5\times 10^{-2},\, 10^{-1}\},
\end{split}
\end{equation}
and at each value of $\kappa$ we apply the sufficiency test of Eq.~\eqref{eq:mode_selection_containment}.

\begin{figure}[tbp]
  \centering
  \includegraphics[width=0.93\columnwidth]{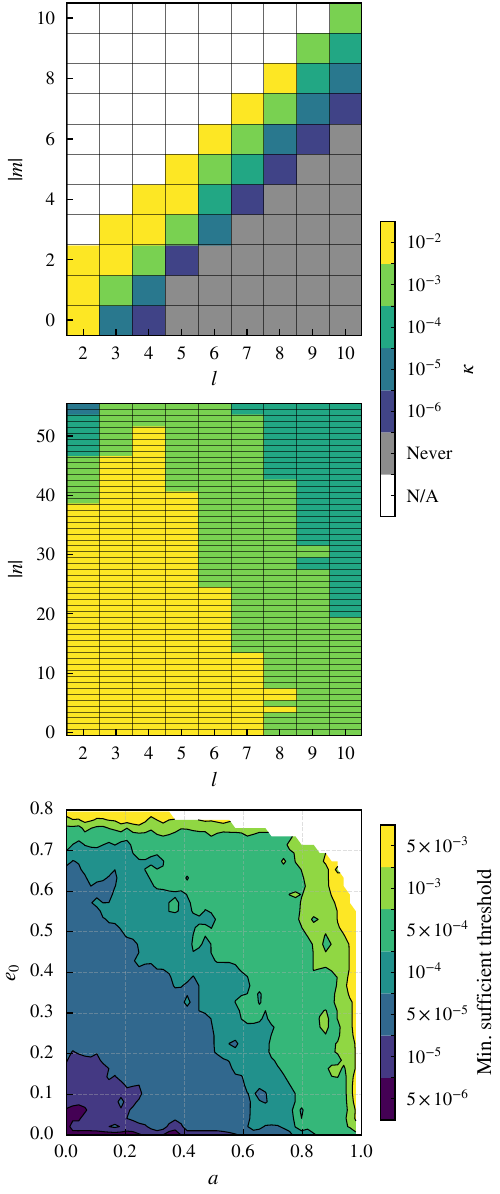}
  \caption{Mode selection and sufficiency analysis over the exploratory parameter domain of Eq.~\eqref{eq:initial-exploratory-domain}, using the original FEW mode bounds of Eq.~\eqref{eq:mode_bound_current}. The top and middle panels show the union of modes occurring at each mode-selection threshold $\kappa$, projected onto $(l,|m|)$ and $(l,|n|)$ space respectively, with modes selected at stricter thresholds overlaid on top of those at more lenient ones. The bottom panel shows, for each point in the restricted parameter space, the minimum threshold $\kappa$ at which the mode set is sufficient [Eq.~\eqref{eq:mode_selection_containment}].}
  \label{fig:ModalOccurrenceAndContainment}
\end{figure}

The results from this procedure are plotted in Fig.~\ref{fig:ModalOccurrenceAndContainment}. The top and middle panels show the modes that occur at each threshold in $(l,|m|)$ and $(l,|n|)$ space. For each threshold value, we take the union of selected modes across all points sampled in parameter space. We find that $\kappa = 10^{-2}$ is the strictest threshold at which the current mode set is sufficient at every sampled point, according to Eq.~\eqref{eq:mode_selection_containment}. Therefore, by this sufficiency test, this is the strictest threshold at which the current bounds cover our sampled parameter space, under the assumption of a flat PSD curve (i.e., white noise). We note that, in all cases, the mode content does not extend beyond $l - \vert m \vert = 4$, which is representative of results over a broader parameter range.

The bottom panel of Fig.~\ref{fig:ModalOccurrenceAndContainment} shows the minimum threshold $\kappa$ at which the mode set is sufficient at each point in parameter space. Regions of high spin and high initial eccentricity are most severely limited by the mode bounds, through the $l$- and $n$-index truncation limits respectively, as the selected modes reach the boundary of the available mode range by $\kappa \simeq 10^{-3}$. At stricter thresholds, the truncation limits most likely exclude important mode content, and the mode set is insufficient across the majority of the domain. Consequently, at FEW's default threshold, $\kappa = 10^{-5}$, the current bounds are sufficient only in a narrow region of parameter space ($a \lesssim 0.2$, $e_0 \lesssim 0.1$). Even this restricted parameter sweep highlights that $\kappa$ no longer serves as a faithful proxy for waveform accuracy across different portions of the FEW domain, particularly for stricter thresholds $\kappa \lesssim 10^{-3}$. These limitations are expected to worsen across broader mass ratios and initial separations, motivating the extension of the mode bounds of the \texttt{AmpInterpKerrEccEq} model. This extension is the focus of the remainder of this work.

The next section aims to address these concerns by extending the mode content across the three $(l,m,n)$ indices to improve the breadth of parameter space sufficiently covered by the modeled mode set. We note that the current model includes too many $l - \vert m \vert > 4$ modes but truncates the $l$- and $n$-indices at insufficiently small values if one wants to model binaries with moderate spins and eccentricities to high accuracy. Also, the $n$-index truncation should be dynamically applied across the $l$-index range, rather than fixed at a single value for all spherical harmonic pairs $(l,m)$. This requires the creation of a new mode set for use in this eccentric equatorial FEW model. Building upon the analysis of this section, we outline a new approach for producing a more extensive mode set that improves the accuracy of waveform generation across a larger region of parameter space.


\section{Extended mode space}
\label{sec:extended-modal-space}

\begin{figure}[t]
  \includegraphics[width=0.95\linewidth]{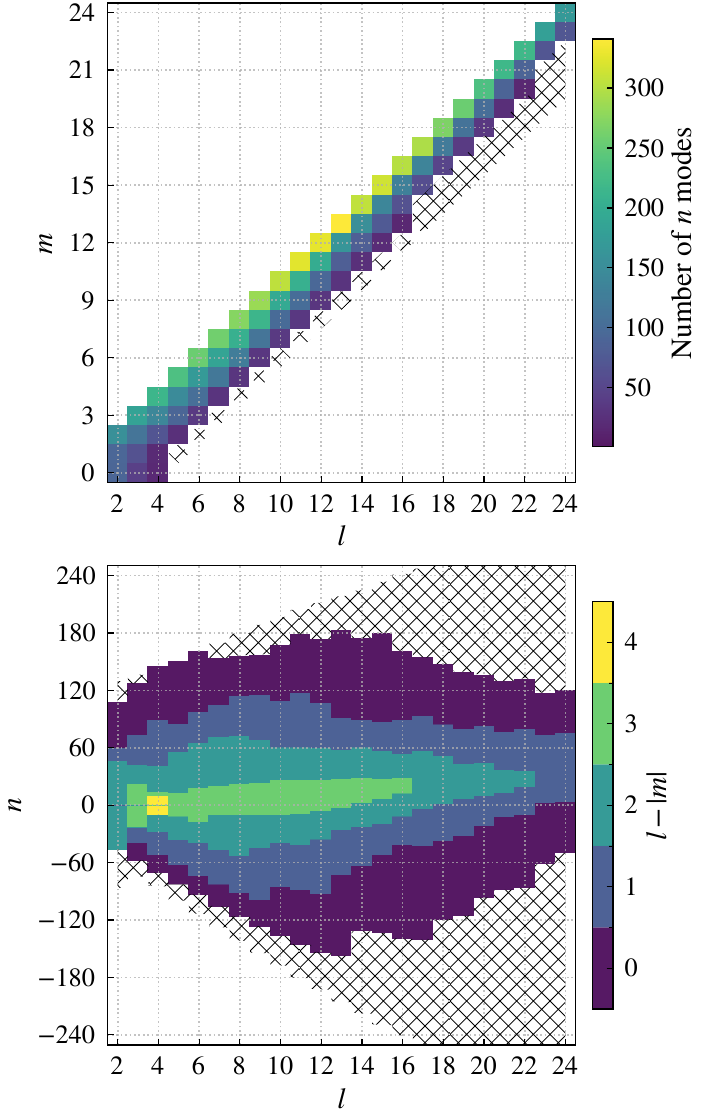}
  \caption{The extended mode set is shown as the union of the hatched and colored modes, generated through pointwise amplitude calculation. From this, the down-selected final mode set is shown as the colored modes where the top panel illustrates the $n$-mode density across $(l,m)$ space, while the bottom panel shows the included modes in $(l,n)$ space across the retained $l - \vert m \vert$ bands. The final mode set was extracted using mode selection from integrated powers of inspiral trajectories across parameter space. The final mode set comprises the union of the flat PSD mode selection at $\kappa=10^{-5}$ and the LISA PSD mode selection at $d_L^{\min} = 0.25\,\mathrm{Gpc}$, with each occupied $(l,m)$ band extended by two buffer modes at each end of its $n$-range (Sec.~\ref{sec:extended-modal-space.exploring-parameter-space}).}
  \label{fig:containment-modes-tall}
\end{figure}

As shown in Fig.~\ref{fig:gibbs-ringing}, the current FEW \texttt{FastKerrEccentricEquatorialFlux} model is insufficient to resolve Gibbs ringing at high eccentricities. In Sec.~\ref{sec:understanding-mode-selection}, we demonstrated that this truncation also likely causes the model to fall short of the accuracy implied by FEW's mode-selection threshold $\kappa$ at moderate and high eccentricities, as well as at high spins. In Fig.~\ref{fig:containment-modes-tall}, we present a new, expanded mode set that improves the overall accuracy of the \texttt{FastKerrEccentricEquatorialFlux} model, while keeping the memory needed to store the spline coefficients of the precomputed modes manageable. This expanded set stores $11{,}206$ modes with $m \geq 0$, $l \leq 24$, and $-157 \leq n \leq 183$. Only the $l - m \leq 1$ bands extend to $l = 24$; the $l-m = 2$ and $3$ bands end at $l = 22$ and $16$, respectively, and only $(l,m)=(4,0)$ is retained from the $l-m = 4$ band. The $m<0$ modes are obtained via the symmetry of Eq.~\eqref{eq:conj_symmetry}. While the current FEW model uses a uniform $n_\mathrm{max}$ across all $l$ and $m$ (see Fig.~\ref{fig:CurrentModalSpaceVaryParameters}), the new mode space is non-uniform in both $(l,m)$ and $(l,n)$. The precomputed amplitude data for these modes are sampled at 23,426 points in parameter space and occupy $4.2$~GB in memory, compared to $5.1$~GB for the current model, which stores fewer modes on a denser grid (Sec.~\ref{sec:extended-modal-space.expanding-the-set}). The extended mode set is available through Zenodo \cite{sheridan_2026_25016547} and its implementation within \FEW{} through GitHub \cite{FEW_modeindices_2026, katz_2026_25066695}. 

In the remainder of this section, we describe how we constructed this new mode set. In Sec.~\ref{sec:extended-modal-space.expanding-the-set}, we discuss which modes we computed and our process for computing them. These form a conservatively large set of amplitudes (hatched boxes in Fig.~\ref{fig:containment-modes-tall}), from which we down-select the final set of 11,206 modes (filled boxes in Fig.~\ref{fig:containment-modes-tall}). We refer to the large extended and final down-selected mode sets as $\cal S_{\rm ext}$ and $\cal S_{\rm new}$, respectively. In Sec.~\ref{sec:extended-modal-space.defining-accuracy-limits}, we introduce the two accuracy goals used to decide which modes are retained in an updated \texttt{AmpInterpKerrEccEq} module within the \texttt{FastKerrEccentricEquatorialFlux} model. The first is to resolve mismatches down to $\sim 10^{-5}$ using a flat PSD for all sampled systems. 
The second is to produce waveforms that are ``indistinguishable'' (or free of parameter bias) for sources as close as $0.25$~Gpc, based on LISA SNR estimates. In Sec.~\ref{sec:extended-modal-space.exploring-parameter-space}, we apply FEW's mode-selection procedure (described in Sec.~\ref{sec:few-eccentric-equatorial}) with these accuracy requirements to roughly $1.2$ million systems across parameter space. We then form the final mode set in Fig.~\ref{fig:containment-modes-tall} from the union of the modes selected for each system.

\subsection{Expanding the set of available modes}
\label{sec:extended-modal-space.expanding-the-set}

As described in Ref.~\cite{chapman2025efficient}, the amplitudes $\mathcal{A}_{lmkn}$ are precomputed and stored as functions of the orbital parameters $(a,p,e,x=1)$. Therefore, one not only needs to decide which $(l,m,k=0,n)$-modes to calculate, but also at which points in parameter space to calculate them. We sample the amplitudes in $(a,p,e)$ using the same interpolation coordinates as the current \texttt{FastKerrEccentricEquatorialFlux} model (see App.~B of Ref.~\cite{chapman2025efficient}), but on coarser grids. The original amplitudes were sampled on two grids: an inner grid ($p$ values closer to the separatrix) with $33\times 33 \times 33$ points and an outer grid ($p$ values farther from the separatrix) with $17 \times 17 \times 33$ points. In this work, we remove every other node of the inner grid along the $p$-dependent coordinate (denoted $u$ in Ref.~\cite{chapman2025efficient}), yielding $17\times 33 \times 33$ points, and every other node of the outer grid along the $a$-dependent coordinate (denoted $Z$ in Ref.~\cite{chapman2025efficient}), yielding $17\times 17\times 17$ points. The resulting $23{,}426$ grid points roughly halve the memory needed per mode. Downsampling the outer grid introduces negligible error. Downsampling the inner grid, however, degrades the accuracy of the amplitudes near the separatrix: for $e \leq 0.8$, the worst-case mode-summed mismatch with the original amplitudes is $\sim 2\times 10^{-2}$ for $p-p_{\rm sep}\geq 0.1$ and reaches $\sim 10^{-1}$ closer to the separatrix. We quantify this error in App.~\ref{app:interp-error} and discuss its implications in Sec.~\ref{sec:limitations.grid}.

At each $(a,p,e)$ point, we do not compute every amplitude within a predefined
mode ``box,'' as was done for the mode limits of the current
\texttt{FastKerrEccentricEquatorialFlux} model given in
Eq.~\eqref{eq:mode_bound_current}. Instead, we fix $k=0$ and adaptively choose the number of $n$-modes to calculate for a given $(l,m)$. To do so, we compute the summed amplitude, at fixed $(a,p,e,x=1)$,
\begin{align}
    \mathcal{A}^{[N_-,N_+]}_{lm}(\Phi_r)
    = \sum_{n=n_0 -N_-}^{n_0 + N_+} \mathcal{A}_{lm0n}e^{-in\Phi_r}.
\end{align}
For the initial harmonic, we set $n_0 = \mathrm{sgn}(a) \lfloor m  (1-e)^{-3/2}\rfloor$, where $\mathrm{sgn}(x)$ is the sign of $x$ with $\mathrm{sgn}(0)=1$ and where $\lfloor x \rfloor$ denotes the floor of $x$. This approximates the peak of the $n$-mode spectrum, set by the scaling of the radial period with eccentricity as $e \to 1$. We then begin with $N_+=N_- =6$ and increase $N_+$ in steps of $2$ until the integrated mismatch over the radial phase,
\begin{align}
    \mathcal{M}_{\Phi_r}(\mathcal{B}_{lm}, \mathcal{C}_{lm}) &= 1
    - \frac{(\mathcal{B}_{lm} | \mathcal{C}_{lm})_{\Phi_r}}
    {\sqrt{(\mathcal{B}_{lm} | \mathcal{B}_{lm})_{\Phi_r}
    (\mathcal{C}_{lm} | \mathcal{C}_{lm})_{\Phi_r}}},
    \\
    (\mathcal{B}_{lm} | \mathcal{C}_{lm})_{\Phi_r} &\equiv
    \int_0^{2\pi} \frac{d\Phi_r}{2\pi} \mathcal{B}_{lm}(\Phi_r)
    \mathcal{C}^*_{lm}(\Phi_r),
\end{align}
between $\mathcal{A}^{[N_-,N_+]}_{lm}$ and $\mathcal{A}^{[N_-,N_+-2]}_{lm}$ [i.e., $\mathcal{M}_{\Phi_r}(\mathcal{A}^{[N_-,N_+]}_{lm}, \mathcal{A}^{[N_-,N_+-2]}_{lm})$] drops below a tolerance $\epsilon_{\rm tol}$. We then repeat this process for $N_-$, extending it in steps of 2 until the mismatch again drops below $\epsilon_{\rm tol}$. To be conservative, we set $\epsilon_{\rm tol}=10^{-9}$ and initially retain all $n$-modes in the range $-N_-\leq n - n_0 \leq N_+$.

Our choice of $(l,m)$-modes is then informed by the analysis in Sec.~\ref{sec:understanding-mode-selection}. We include all modes with $l \leq l_{\rm max}$, $m \geq 0$, and $l - m \leq 4$. The $m<0$ modes are not stored but obtained via the conjugate symmetry relation of Eq.~\eqref{eq:conj_symmetry}. To choose $l_{\rm max}$, we examined how the amplitudes decay in $l$ across different points in parameter space. We estimate that $20 \lesssim l_{\rm max} \lesssim 30$ is needed to resolve all amplitudes with magnitudes down to $\sim 10^{-7}$ relative to the peak magnitude. Because this number of $l$-modes extends well past the harmonic content included in most models in the literature \cite{hughes2021adiabatic, katz2021fast, chapman2025efficient, Khalvati:2024tzz}, we settle on the intermediate value $l_{\rm max} = 24$, which reduces the computational cost of producing higher $l$-modes and the memory cost of storing these amplitudes. We discuss the impact of this truncation in Sec.~\ref{sec:results.restricted}.

To create a unified mode set, we take the union of all $(l,m,0,n)$-modes computed across all points in parameter space. If no amplitude is stored for a given $(l,m,0,n)$ at a grid point, we set its value there to be zero. Because the mismatch measures the relative rather than absolute strength of the $n$-modes, the resulting set includes thousands of extremely weak modes. Since peak $(l,m,0,n)$ modes typically possess magnitudes of $\sim 0.1$--$1$, we discard all modes with magnitudes $< 10^{-8}$. This provides an extended mode set $\cal S_{\rm ext}$, which consists of 35,344 modes and is depicted by the hatched boxes in Fig.~\ref{fig:containment-modes-tall}. To limit the memory overhead of the mode-selection sweeps in Sec.~\ref{sec:extended-modal-space.exploring-parameter-space}, we store $\cal S_{\rm ext}$ on a further downsampled grid, with $17\times 17\times 17$ points in each the inner and outer grids (9,826 points in total). On the 23,426-point grid used for the final mode set, $\cal S_{\rm ext}$ would require $\sim 13$ GB.

We emphasize that this procedure only accounts for the strength of each mode at individual points in parameter space. When building waveforms, we instead want to retain modes based on their integrated power, which depends on how the modes vary along a trajectory as it evolves through $(p,e)$. In the following sections, we describe how we determine which modes in this extended set can be discarded without diminishing the accuracy of the modeled gravitational wave signal.

\subsection{Defining accuracy limits}
\label{sec:extended-modal-space.defining-accuracy-limits}

To determine the relevant modes for the \texttt{FastKerrEccentricEquatorialFlux} model, we apply FEW's mode-selection algorithm (see Eq.~\eqref{eq:mode_selection} and Sec.~\ref{sec:few-eccentric-equatorial}) to our extended mode set for approximately $1.2 \times 10^6$ uniformly drawn points across the model parameter space. The relevant mode set is then constructed from the union of all modes that are retained by the filtering process. Which modes are retained depends on how accurate we want the model to be in different regions of parameter space. As discussed in Sec.~\ref{sec:understanding-mode-selection}, the accuracy of the final waveform due to the mode-selection process depends on several factors: the total number of available modes, the value of the mode-selection threshold $\kappa$, and the reference PSD curve. The reference PSD provides a measure of the absolute importance of each mode and $\kappa$ the relative importance. The total number of available modes then impacts how well $\kappa$ approximates the mismatch between the filtered waveform and a waveform that includes all modes, as discussed in App.~\ref{app:relating-the-waveform}.

Therefore, we perform mode selection using two different choices for the PSD: (1) a flat (white-noise) PSD to provide a frequency- and thus detector-agnostic measure of each mode's relative power contribution; and (2) an approximation of the LISA PSD provided by FEW using the SciRDv1 sensitivity curve \cite{Babak:2021mhe, Karnesis:2021tsh, Robson:2018ifk}, which is sky-averaged.\footnote{We do not model the time-dependent LISA response or time-delay interferometry (TDI), so results weighted by the LISA PSD should be taken as approximate but indicative of more realistic calculations.} 
When using the flat PSD, we want to retain enough modes in our new mode set $\cal S_{\rm new}$ such that $\cal S_{\rm new}$ is sufficient [see Eq.~\eqref{eq:mode_selection_containment}] at each point in parameter space down to a minimum threshold of $\kappa = 10^{-5}$. This is the default tolerance within FEW and corresponds to a conservatively stringent mismatch requirement for EMRI waveforms. We note that the mode-selection threshold $\kappa$ is measured against the total power summed over the full extended mode set $\mathcal{S}_{\rm ext}$, and we assume that modes beyond those available contribute negligibly to the total integrated power. The impact of this assumption is discussed further in App.~\ref{app:relating-the-waveform}. We note that systems with total mass $\sim 10^6 M_\odot$ produce signals that lie in the most sensitive region of the LISA detector, where its PSD is relatively flat. (See App.~\ref{app:relative-mode-strength} for related discussion.) Therefore, for these systems, performing mode selection with the flat and LISA PSDs leads to similar results.

However, when we consider the LISA PSD and a wider range of binary masses, requiring a threshold value of $\kappa = 10^{-5}$ uniformly across parameter space is too stringent a requirement. The sensitive band of the LISA PSD curve lies approximately within the range of frequencies $10^{-3}  \, \mathrm{ Hz} \lesssim f \lesssim 10^{-1} \, \mathrm{ Hz}$, meaning that there exist many physical systems whose modes largely contribute to the waveform at frequencies outside of the sensitive band. While these modes might be relatively important in terms of the mismatch, they may not be important to model if the absolute power, or signal-to-noise ratio (SNR), of the signal is too weak to be detectable. 

To determine the appropriate mismatch value, and thus mode-selection threshold, we make use of the \textit{indistinguishability criterion} \cite{Lindblom:2008cm, Lindblom:2009ux, Flanagan:1997sx}, which relates the SNR to the maximum mismatch for which two signals cannot be distinguished, such that any bias incurred when recovering the parameters of one signal with the other lies within statistical uncertainty \cite{Cutler:2007mi}. In the high-SNR limit this is expressed as \cite{Baird:2012cu}
\begin{align}\label{eq:indist-criterion}
    \mathcal{M} < \frac{\chi^2_D(1-\mathcal{P})}{2 \rho^2},
\end{align}
where $\rho$ is the SNR of the signal \cite{Owen:1995tm}, $\mathcal{M}$ is the mismatch between the modeled and reference (or ``true'') signals [see Eq.~\eqref{eq:waveform_mismatch}], and $\chi^2_D(1-\mathcal{P})$ is the value of a chi-square random variable with $D$ degrees of freedom that is exceeded with probability $1-\mathcal{P}$. Waveforms satisfying Eq.~\eqref{eq:indist-criterion} lie within the region containing a fraction $\mathcal{P}$ of the posterior probability about the maximum-likelihood parameters. Here $D$ is the number of model parameters that are not maximized over when computing $\mathcal{M}$. While the normalized mismatch effectively maximizes over $d_L$, we do not maximize over any other parameters in our analysis. Therefore, we have $D = 8$, corresponding to the parameters $\{m_1, m_2, a, p_0, e_0, \theta, \Phi_{\phi 0}, \Phi_{r0}\}$. The $1\sigma$ region of an eight-dimensional Gaussian posterior ($\mathcal{P} = 0.683$) then corresponds to $\chi^2_8(0.317) = 9.30$.

With this indistinguishability criterion, the required threshold $\kappa$ then solely depends on the signal SNR. Since the SNR is inversely proportional to the luminosity distance, $\rho \propto 1/d_L$, this translates to setting a minimum distance threshold $d_L^{\rm min}$ rather than a fixed minimum threshold. Therefore, given a minimum distance threshold and Eq.~\eqref{eq:indist-criterion}, we determine the minimum threshold via
\begin{equation}\label{eq:kappa_from_snr}
    \kappa_{\min}(\boldsymbol{\theta}) = \frac{10}{2 \rho^2_{\rm eff}(\boldsymbol{\theta}; \, d_L^{\rm min})},
\end{equation}
where we approximate the square of the SNR from \FEW{}'s mode-selection power estimates,
\begin{align}\label{eq:snr-proxy}
    \rho^2_{\rm eff} = 2\left( \frac{G M_\odot}{c^2 \, 1 \, \mathrm{Gpc}} \right)^2 \left( \frac{\mu}{ M_\odot} \right)^2 \left( \frac{1 \, \mathrm{Gpc}}{d_L} \right)^2 \sum_i P_i ,
\end{align}
where $P_i$ is the LISA PSD weighted integrated power of Eq.~\eqref{eq:mode_power}, and the sum over these powers, $\sum_i P_i$, is carried out over the entire modeled mode set. For simplicity, we adopt the comparable threshold $\chi^2_D(1-\mathcal{P}) = 10$, corresponding to $\mathcal{P} \approx 0.73$, or approximately $1.1\sigma$. We discuss how this impacts the interpretation of our results in Sec.~\ref{sec:limitations.snr}, particularly if one takes the more conservative choice of $D=5$ for the five intrinsic parameters of the model.

Therefore, for the LISA PSD, we aim to retain enough modes such that $\cal S_{\rm new}$ is sufficient at each point in parameter space down to a minimum distance threshold $d_L^{\rm min} = 0.25 \,\mathrm{Gpc}$. The equivalent distance for $D=5$, with $\chi^2_5(1-0.683) = 5.89$, is approximately $0.33 \, \mathrm{Gpc}$ (see Sec.~\ref{sec:limitations.snr}). This balances the expected EMRI distances against the cost of including more modes. Given that most EMRI systems are expected to lie beyond $1 \,\mathrm{Gpc}$, we consider this conservative \cite{Babak:2017tow, Amaro-Seoane:2007osp}, with $z\sim 1$ ($d_L \simeq 6.7 \, \mathrm{Gpc}$) often used as a standard benchmark source redshift \cite{LISA:2024hlh, Naoz:2023hpz}. 

We note that the minimum distance threshold can lead to a mode-selection threshold value that is not necessarily bounded at $\kappa = 10^{-5}$ and can reach lower, stricter values. For high SNR systems at a luminosity distance $d_L^{\min} = 0.25 \, \rm Gpc$, typical {minimum} mode-selection thresholds are $\kappa_{\min} \sim \mathcal{O}(10^{-6})$, and the smallest value encountered in our investigation is $\kappa_{\min} \sim 7 \times 10^{-7}$.\footnote{These are indicative thresholds found for systems with parameters $(a, e_0, p_0, m_1, m_2) \sim (0.99, 0.7, 6, 5\times10^6 M_\odot, 90 M_\odot)$. Face-on systems, $\theta \sim 0,\pi$, return higher SNR values, and therefore stricter mode-selection thresholds, due to the preferential quadrupole emission along the polar axis, however with less harmonic content than edge-on systems, $\theta \sim \pi/2$. } 


\subsection{Exploring parameter space and obtaining a new mode set}
\label{sec:extended-modal-space.exploring-parameter-space}

\begin{table}[tbp]
  \centering
    \caption{Representative number of distinct modes selected across parameter space (union over samples) for varying $\kappa$ (flat PSD) and $d_L^{\min}$ (LISA PSD), comparing $\mathcal{S}_{\rm ext}$ ($35{,}344$ modes) and $\mathcal{S}_{\rm new}$ ($11{,}206$ modes) on a common parameter domain with matched sampling density (${\sim}\,6.6\times10^{5}$ samples per set), averaged over three random draws. At strict thresholds, $\mathcal{S}_{\rm ext}$ selects more modes than $\mathcal{S}_{\rm new}$ due to greater mode availability. At large $d_L^{\min}$, $\mathcal{S}_{\rm new}$ selects slightly more modes ($2$--$8\%$), with no such excess in the flat PSD counts. This discrepancy is most likely due to the sparser amplitude grid used for $\cal S_{\rm ext}$ (Sec.~\ref{sec:extended-modal-space.expanding-the-set}). Recall that $\mathcal{S}_{\rm new}$ is the union of modes selected with $\mathcal{S}_{\rm ext}$ at $\kappa = 10^{-5}$ and $d_L^{\min} = 0.25\,\mathrm{Gpc}$, together with additional buffer modes.}
  \label{tab:modes_numbers_combined}
  \vspace{0.5em}
  \setlength{\tabcolsep}{7pt}
  \begin{tabular}{c c c !{\vrule width 1.2pt} c c c}
    \toprule
    \multicolumn{3}{c !{\vrule width 1.2pt}}{\textbf{Flat}}
      & \multicolumn{3}{c}{\textbf{LISA}} \\
    \cmidrule(r){1-3}\cmidrule(l){4-6}
    $\kappa$ & $\mathcal{S}_{\rm ext}$ & $\mathcal{S}_{\rm new}$
      & $d_L^{\min}$ [Gpc] & $\mathcal{S}_{\rm ext}$ & $\mathcal{S}_{\rm new}$ \\
    \midrule
    $1\times10^{-1}$ & $257$   & $254$   & $5.00$ & $1768$  & $1903$  \\
    $5\times10^{-2}$ & $432$   & $420$   & $3.00$ & $2563$  & $2692$  \\
    $1\times10^{-2}$ & $1068$  & $993$   & $2.00$ & $3339$  & $3428$  \\
    $1\times10^{-3}$ & $2795$  & $2544$  & $1.00$ & $4829$  & $4936$  \\
    $1\times10^{-4}$ & $5606$  & $4998$  & $0.75$ & $5570$  & $5679$  \\
    $1\times10^{-5}$ & $9569$  & $8419$  & $0.50$ & $6721$  & $6742$  \\
    $1\times10^{-6}$ & $14375$ & $10816$ & $0.25$ & $8999$  & $8716$  \\
    $1\times10^{-7}$ & $19565$ & $11136$ & $0.10$ & $12499$ & $10313$ \\
                     &         &         & $0.01$ & $22035$ & $11063$ \\
    \bottomrule
  \end{tabular}
\end{table}

To construct the mode set $\mathcal{S}_{\rm new}$ we apply the FEW mode-selection procedure to randomly sampled points across parameter space using the threshold values presented in Sec.~\ref{sec:extended-modal-space.defining-accuracy-limits}, then take the union of all selected modes to capture the full set of required modes within the sampled parameter space. We sample a six-dimensional parameter space $\Theta \subset \mathbb{R}^6$, defined by the vector:
\begin{equation}\label{eq:sampled_parameters}
\boldsymbol{\theta} = \{ a, e_0, \delta p_0, \theta, \log_{10}(m_1), \log_{10}(m_2) \},
\end{equation}
where the parameter bounds used to construct $\cal S_{\rm new}$ from $\cal S_{\rm ext}$ are defined in App.~\ref{app:parameter-space-sweep}. 
Rather than sampling $p_0$ directly, we sample an offset $\delta p_0 \geq 0$ relative to the minimum semi-latus rectum $p_{0,\min}(a, e_0, m_1, m_2)$ corresponding to an inspiral duration of exactly $T = 0.1\,\mathrm{yr}$. The physical $p_0$ value is then recovered via an interpolated surface as
\begin{equation}\label{eq:interpolated_p0}
p_0 = p_{0,\min}(a, e_0, m_1, m_2)\big|_{T=0.1\,\mathrm{yr}} + \delta p_0,
\end{equation}
thereby guaranteeing that every sampled trajectory has a minimum inspiral duration of $T = 0.1\,\mathrm{yr}$.\footnote{Short inspirals typically accumulate insufficient SNR for detection; a cutoff of $\mathcal{O}(1\,\mathrm{month})$ is a conventional choice in the recent literature \cite{Fantoccoli:2026kax, Speri:2025ucn}.} Each sampled trajectory is integrated and its selected modes tracked at each mode-selection threshold and luminosity distance, for the flat and LISA PSD curves, respectively.

\begin{table}[tbp]
  \centering
  \caption{Global parameter bounds throughout the parameter sweeps, with additional sampling performed on subregions within these bounds. The semi-latus rectum, $p_0$, is calculated adaptively using the other intrinsic parameters, to guarantee a minimum $T=0.1 \,\mathrm{yr}$.}
  \label{tab:global_parameter_bounds}
  \renewcommand{\arraystretch}{1.15}
  \begin{tabular*}{\columnwidth}{@{\extracolsep{\fill}} l ccccccc @{}}
    \toprule
    & $a$ & $e_0$ & $\theta$ & $T$ [yr] & $\delta p_{0}$
    & $\log_{10}\dfrac{m_1}{M_\odot}$ & $\log_{10}\dfrac{m_2}{M_\odot}$ \\
    \midrule
    Min & $-0.998$ & $0.0$ & $0$   & $0.10$  & $0.01$ & $5.0$ & $1.0$ \\
    Max & $+0.998$  & $0.8$ & $\pi$ & $10.0$ & $30.0$ & $7.7$ & $2.0$ \\
    \bottomrule
  \end{tabular*}
\end{table}

As highlighted by our mode-selection investigation in Sec.~\ref{sec:understanding-mode-selection}, different regions of parameter space excite modes in different directions within the $(l,m,n)$ mode space. In particular, systems with high initial eccentricity excite a broad range of $n$-indices, while systems of high primary mass and small initial semi-latus rectum excite higher multipole spherical harmonics, $(l,m)$. High primary masses also extend the mode content outward in all index directions, particularly in $l$.

Therefore, we employ a two-part strategy for efficiently sampling parameter space, while also focusing on regions that maximize the mode content required by the FEW mode-selection process. First, we define separate subregions of parameter space to carry out the sampling, allowing us to over-sample specific focus regions. Second, for each subregion we define a skew-uniform distribution that focuses parameter sampling toward the boundary values that maximize the selected mode bounds. The exact bounds used to construct $\cal S_{\rm new}$ from $\cal S_{\rm ext}$ are detailed in App.~\ref{app:parameter-space-sweep}, differing from the bounds used to assess the new mode set, described below in Sec.~\ref{sec:parameter-sweep-results}.

\begin{figure*}[btp]
  \centering
  \includegraphics[width=0.98\textwidth]{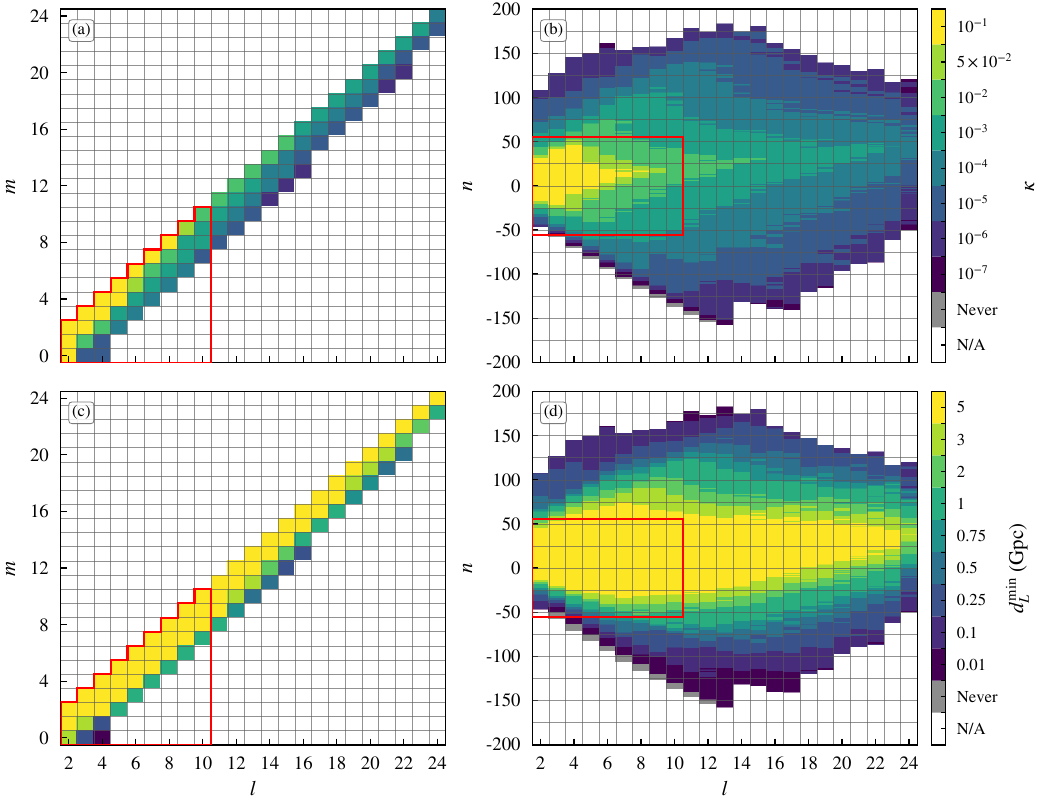}
  \caption{The mode occurrences from the full parameter sweep over the space defined by Table~\ref{tab:global_parameter_bounds} using the new mode set, $\mathcal{S}_{\rm new}$. Panels (a) and (b) show the selected modes across $(l,|m|)$ and $(l,n)$ space for a flat PSD over all mode-selection thresholds considered; similarly, panels (c) and (d) show the modes selected for a LISA PSD over the various luminosity distances considered. The mode content required to cover parameter space grows in number for stricter threshold and distance accuracies. The old mode range of Eq.~\eqref{eq:mode_bound_current} is bounded by the red lines.}
  \label{fig:mode_occurrences}
\end{figure*}

\begin{figure*}[btp]
  \centering
  \includegraphics[width=0.9\textwidth]{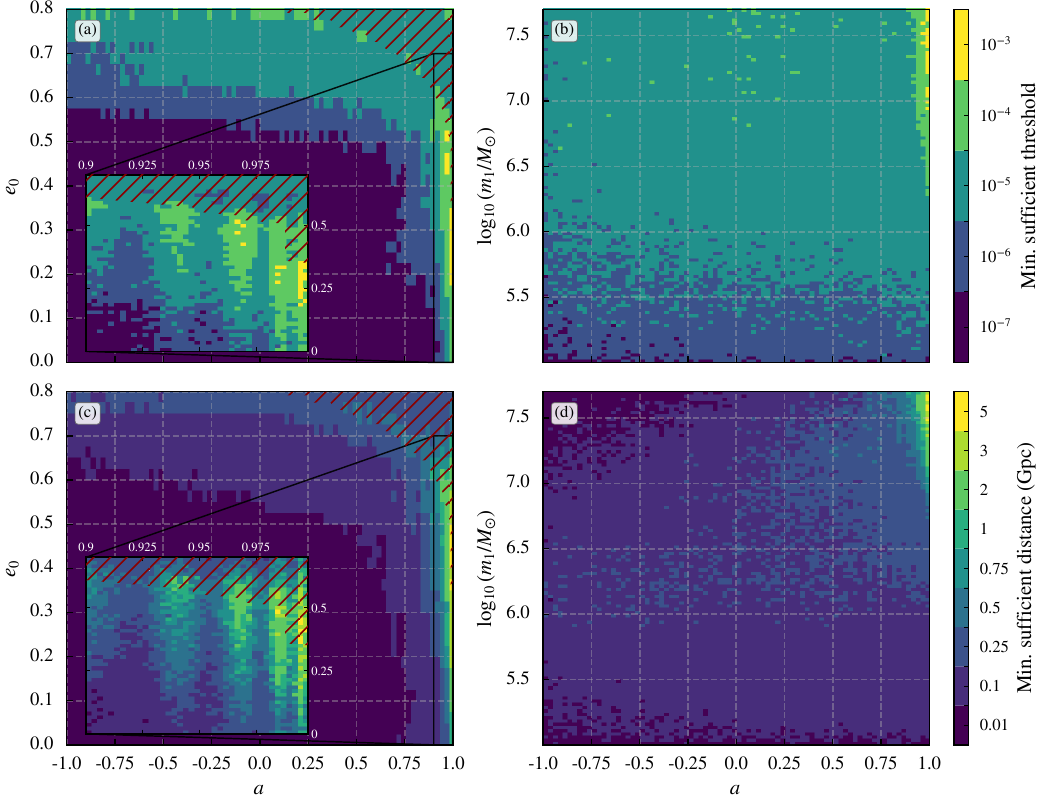}
  \caption{Binned parameter space coverage from the full parameter sweep over the space defined by Table~\ref{tab:global_parameter_bounds} using the new mode set, $\mathcal{S}_{\rm new}$. Panels (a) and (b) focus on the flat PSD results, while panels (c) and (d) focus on the LISA PSD results. We bin the space into grid cells. We then compute the minimum sufficient mode-selection or distance threshold calculated for all samples within each grid cell. The cell is then colored by the maximum of these values. The insets in panels (a) and (c) zoom in on the high-spin region $a \geq 0.9$, and red hatching marks the region where the trajectory grid cannot reach a $T=0.1\,\mathrm{yr}$ inspiral (see Sec.~\ref{sec:limitations.trajectory}). We see $\mathcal{S}_{\rm new}$ sufficiently covers a broad range of the parameter space down to desired accuracies $\kappa=10^{-5}$ and $d_L^{\min}=0.25 \,\mathrm{Gpc}$, though this coverage deteriorates at high primary spin, high primary mass, and high initial eccentricity. The wave-like structure in the high-spin insets may be related to amplitude interpolation error at small $p_0$ (see Sec.~\ref{sec:limitations.grid}).}
  \label{fig:param_coverages}
\end{figure*}

At each parameter sample, we first apply the mode selection algorithm to the fully extended mode set $\mathcal{S}_{\rm ext}$ for selection and distance thresholds
\begin{equation}\label{eq:thresholds_list}
\begin{split}
\kappa \in \{10^{-7}, &\, 10^{-6},\, 10^{-5},\, 10^{-4},\, \\       &10^{-3},\, 10^{-2},\, 5\times10^{-2},\, 10^{-1}\},
\end{split}
\end{equation}
and
\begin{equation}\label{eq:distances_list}
d_L^{\rm min} \in \{0.01,\, 0.1,\, 0.25,\, 0.5,\, 0.75,\, 1,\, 2,\, 3,\, 5\} \, \mathrm{Gpc}.
\end{equation}
The number of retained modes at each threshold and luminosity distance is recorded in Table~\ref{tab:modes_numbers_combined}. From these selections, we build $\mathcal{S}_{\rm new}$ from the union of the flat PSD mode selection at $\kappa = 10^{-5}$ and the LISA PSD mode selection at $d_L^{\min} = 0.25\,\mathrm{Gpc}$, for reasons outlined in Sec.~\ref{sec:extended-modal-space.defining-accuracy-limits}. The union of these two selections contains $10{,}878$ modes, which occupy 82 of the 112 $(l,m)$ bands in $\mathcal{S}_{\rm ext}$. To allow for uncertainty in the $n$-truncation, we extend each of these 82 bands by two modes beyond its largest and its smallest selected $n$. This adds $328$ modes and leads to the final union set of $11{,}206$ modes shown in color in Fig.~\ref{fig:containment-modes-tall}. Five of these buffer modes, in the $(l,m)=(4,4)$, $(5,5)$, and $(6,6)$ bands, lie beyond the largest $n$ computed for their band in $\mathcal{S}_{\rm ext}$. Their amplitudes are therefore set to zero. Since mode selections at more lenient thresholds and larger distances are essentially subsets of these stricter selections, $\mathcal{S}_{\rm new}$ also contains the modes selected at any less demanding accuracy level. We see in Table~\ref{tab:modes_numbers_combined} that the selected mode number for $\mathcal{S}_{\rm ext}$ diverges from $\mathcal{S}_{\rm new}$ at strict power thresholds and luminosity distances, resulting in greater values due to the increased available mode content. However, for lenient thresholds and distances, there exists a slight discrepancy between the two mode sets for the LISA PSD, which is most likely due to the sparser amplitude grid used for $\cal S_{\rm ext}$ (Sec.~\ref{sec:extended-modal-space.expanding-the-set}). The increased grid resolution for $\mathcal{S}_{\rm new}$ leads to higher SNR estimates and therefore stricter thresholds, resulting in more selected modes. 


\section{Mode selection across parameter space}
\label{sec:parameter-sweep-results}

To assess the new mode set, we repeat the mode-selection sweep of Sec.~\ref{sec:extended-modal-space.exploring-parameter-space}, however using new global parameter bounds defined in Table~\ref{tab:global_parameter_bounds} (see further details in App.~\ref{app:parameter-space-sweep}) with $\mathcal{S}_{\rm new}$ serving as both the total available mode content and $\mathcal{S}_{\rm model}$ in the sufficiency test of Eq.~\eqref{eq:mode_selection_containment}. The extended set $\mathcal{S}_{\rm ext}$ plays no further role. We apply this sweep to the exploratory samples used to construct $\mathcal{S}_{\rm new}$---which span the parameter set $\boldsymbol{\theta}$ defined in Eq.~\eqref{eq:sampled_parameters}---and to an independent set of uniformly drawn validation samples.

We focus on five separate regions to sample. The exact bounds and skew-uniform distributions that we use to randomly sample parameters in each region are detailed in App.~\ref{app:parameter-space-sweep}. To summarize, Region 1 focuses on the full intrinsic parameter space in Table \ref{tab:global_parameter_bounds} but with sampling limited to nearly edge-on systems, $\theta \simeq \pi/2$, which maximizes selected mode content, as explained in App.~\ref{app:modal-selections}. Region 2 focuses on high spin $a \gtrsim 0.9$ and small separations, $\delta p_0 \lesssim 7.0$, aiming to maximize the spherical harmonic content. Region 3 samples high initial eccentricities, with $e_0 \gtrsim 0.45$, while Region 4 samples moderate to high spins, $0.65 \lesssim a \lesssim 0.998$ with appreciable eccentricity, $0.2 \lesssim e_0 \lesssim 0.8$. We also skew the distributions of sampled parameters to high primary masses for Regions 2, 3 and 4. Finally, Region 5 samples the full global parameter bounds defined in Table \ref{tab:global_parameter_bounds} with only mild skewing. In contrast to Region 1, Region 5 also samples over all viewing angles. Across all five regions, we randomly draw a total of $N_s=2{,}374{,}981$ exploratory and $N_s=365{,}000$ validation parameter samples.

Based on the validation samples, we estimate that $\mathcal{S}_{\rm new}$ is sufficient at our target accuracies, $\kappa = 10^{-5}$ for a flat PSD and $d_L^{\min} = 0.25\,\mathrm{Gpc}$ for the LISA PSD, over more than $99.99\%$ of the parameter space defined in Table~\ref{tab:global_parameter_bounds}. In contrast, the current FEW mode set $\mathcal{S}_{\rm old}$ is sufficient at these accuracy thresholds over only $91.6\%$ (flat PSD) and $96.7\%$ (LISA PSD) of parameter space. 
The remaining points where $\mathcal{S}_{\rm new}$ is insufficient are confined to a \emph{region of insufficient mode content}, which we define as near-extremal prograde spins, small separations, and massive primaries ($a \gtrsim 0.95$, $p_0 \lesssim 10$, and $m_1 \gtrsim 3\times 10^6\,M_\odot$), together with high eccentricities ($e_0 \gtrsim 0.75$).

In Sec.~\ref{sec:results.containment}, we use Eq.~\eqref{eq:mode_selection_containment} and our validation samples to quantify the fraction of parameter space over which $\mathcal{S}_{\rm new}$ is sufficient at our target thresholds and compare this fraction to the parameter space sufficiently covered by $\mathcal{S}_{\rm old}$. In Sec.~\ref{sec:results.old-vs-new}, we then compare waveforms built from the two mode sets and highlight the parameter regions where these waveforms produce large mismatches. Finally, in Sec.~\ref{sec:results.restricted}, we analyze the regions of insufficient mode content, identifying where the mode bounds are limited by our truncation in $l$ or in $n$. We also discuss how this region of insufficient mode content depends on the primary and secondary masses.

\subsection{Parameter-space coverage}
\label{sec:results.containment}

Fig.~\ref{fig:mode_occurrences} shows the union of modes selected from $\mathcal{S}_{\rm new}$ across $(l,|m|)$ and $(l,n)$ for each flat PSD mode-selection threshold in Eq.~\eqref{eq:thresholds_list} and each LISA PSD distance threshold in Eq.~\eqref{eq:distances_list}. For the flat PSD, the maximum indices grow from $l_{\max}=15$ and $|n|_{\max}=75$ at $\kappa=10^{-2}$ to $l_{\max}=24$ and $|n|_{\max}=174$ at $\kappa=10^{-5}$. For the LISA PSD, they grow from $l_{\max}=15$ and $|n|_{\max}=123$ at $d_L^{\min}=1\,\mathrm{Gpc}$ to $l_{\max}=24$ and $|n|_{\max}=165$ at $d_L^{\min}=0.25\,\mathrm{Gpc}$. The largest available radial harmonic, $n_{\max}=183$, is only selected at stricter thresholds.

Fig.~\ref{fig:param_coverages} then maps the coverage of $\mathcal{S}_{\rm new}$ across parameter space. Each bin shows the most conservative (i.e., largest) minimum sufficient threshold among its samples. Over large regions of parameter space, $\mathcal{S}_{\rm new}$ is sufficient down to $\kappa = 10^{-7}$ with a flat PSD and $d_L^{\rm min} = 0.01\,\mathrm{Gpc}$ with a LISA PSD. The points where it is insufficient at the target accuracies are confined to the aforementioned region of insufficient mode content ($a \gtrsim 0.95$, $p_0 \lesssim 10$, $m_1 \gtrsim 3\times 10^6\,M_\odot$, and $e_0 \gtrsim 0.75$). The high-spin insets of panels (a) and (c) also show a wave-like structure in the coverage. This structure lies at small $p_0$, where the downsampled amplitude interpolant is least accurate (Sec.~\ref{sec:limitations.grid}), so it may be partly a numerical artifact of interpolation error rather than a feature of the mode content. Unbinned results for the Region 1 samples, together with further results from the exploratory sweep, are given in App.~\ref{app:further-results}.

\begin{table*}[htbp]
  \centering
\caption{Validation sample coverage $\mathcal{C}_\alpha = 1 - p_{\mathrm{upper},\alpha}$ at confidence
         levels $\alpha = 95\%$ and $99\%$, estimated via the Clopper-Pearson
         upper beta-quantile from $N_s = 110{,}000$ uniformly drawn validation samples,
         for varying mode-selection thresholds (flat PSD) and source distances (LISA PSD).
         Results are shown for both $\mathcal{S}_{\rm new}$ ($11{,}206$ modes) and
         $\mathcal{S}_{\rm old}$ ($6{,}993$ modes).}
  \label{tab:validation_stats_combined}
  \vspace{0.5em}
  \setlength{\tabcolsep}{7pt}
  \renewcommand{\arraystretch}{1.1}
  \begin{tabular}{c c c !{\vrule width 1.2pt} c c c}
    \toprule
    \multicolumn{3}{c !{\vrule width 1.2pt}}{\textbf{Flat}}
      & \multicolumn{3}{c}{\textbf{LISA}} \\
    \cmidrule(r){1-3}\cmidrule(l){4-6}
    $\kappa$ & $\mathcal{S}_{\rm new}$ & $\mathcal{S}_{\rm old}$
      & $d_L^{\min}$ [Gpc] & $\mathcal{S}_{\rm new}$ & $\mathcal{S}_{\rm old}$ \\
    \cmidrule(r){1-3}\cmidrule(l){4-6}
    & \multicolumn{1}{c}{$\mathcal{C}_{95\%} \quad \mathcal{C}_{99\%}$}
    & \multicolumn{1}{c}{$\mathcal{C}_{95\%} \quad \mathcal{C}_{99\%}$}
    & & \multicolumn{1}{c}{$\mathcal{C}_{95\%} \quad \mathcal{C}_{99\%}$}
    & \multicolumn{1}{c}{$\mathcal{C}_{95\%} \quad \mathcal{C}_{99\%}$} \\
    \midrule
    $1\times10^{-1}$ & $0.999973 \quad 0.999958$ & $0.999973 \quad 0.999958$ & $5.00$ & $0.999973 \quad 0.999958$ & $0.999704 \quad 0.999665$ \\
    $5\times10^{-2}$ & $0.999973 \quad 0.999958$ & $0.999973 \quad 0.999958$ & $3.00$ & $0.999973 \quad 0.999958$ & $0.998956 \quad 0.998887$ \\
    $1\times10^{-2}$ & $0.999973 \quad 0.999958$ & $0.999880 \quad 0.999855$ & $2.00$ & $0.999973 \quad 0.999958$ & $0.997812 \quad 0.997713$ \\
    $1\times10^{-3}$ & $0.999973 \quad 0.999958$ & $0.994523 \quad 0.994368$ & $1.00$ & $0.999973 \quad 0.999958$ & $0.993753 \quad 0.993588$ \\
    $1\times10^{-4}$ & $0.999973 \quad 0.999958$ & $0.964922 \quad 0.964541$ & $0.75$ & $0.999973 \quad 0.999958$ & $0.990489 \quad 0.990287$ \\
    $1\times10^{-5}$ & $0.999973 \quad 0.999958$ & $0.916663 \quad 0.916093$ & $0.50$ & $0.999973 \quad 0.999958$ & $0.984179 \quad 0.983920$ \\
    $1\times10^{-6}$ & $0.983605 \quad 0.983341$ & $0.840892 \quad 0.840139$ & $0.25$ & $0.999973 \quad 0.999958$ & $0.967832 \quad 0.967466$ \\
    $1\times10^{-7}$ & $0.885665 \quad 0.885008$ & $0.742802 \quad 0.741902$ & $0.10$ & $0.999204 \quad 0.999143$ & $0.935424 \quad 0.934917$ \\
                     &                           &                           & $0.01$ & $0.947253 \quad 0.946791$ & $0.805114 \quad 0.804299$ \\
    \bottomrule
  \end{tabular}
\end{table*}

Because the exploratory samples are deliberately skewed to maximize mode content, they do not provide a fair statistical measure of the sufficiency of the new mode set across a uniform parameter space. For this we use the validation samples, randomly drawn from a uniform distribution over the full domain of Table~\ref{tab:global_parameter_bounds} (Region 5), for a total of $N_s = 110{,}000$ samples. We use the Clopper-Pearson method \cite{Clopper:1934sws} to compute a conservative upper bound, $p_{\mathrm{upper},\alpha}$, on the fraction of samples for which the mode set is insufficient, at confidence level $\alpha$, and report the coverage $\mathcal{C}_\alpha = 1 - p_{\mathrm{upper},\alpha}$ in Table~\ref{tab:validation_stats_combined} (see App.~\ref{app:parameter-space-sweep} for details). For the target accuracies, $\mathcal{S}_{\rm new}$ is sufficient for all 110,000 validation samples. Therefore, its coverage above $99.99\%$ at both confidence levels is limited only by the size of the validation set. In contrast, $\mathcal{S}_{\rm old}$ achieves only $91.6\%$ (flat PSD) and $96.7\%$ (LISA PSD) at $\mathcal{C}_{95\%}$. The amplitude grids used for both the $\mathcal{S}_{\rm old}$ and $\mathcal{S}_{\rm new}$ coverages are the same interpolated amplitudes discussed in Sec.~\ref{sec:results.old-vs-new} At the strictest accuracies, $\kappa = 10^{-7}$ and $d_L^{\min} = 0.01\,\mathrm{Gpc}$, the coverage of $\mathcal{S}_{\rm new}$ drops to $88.5\%$ and $94.7\%$, while that of $\mathcal{S}_{\rm old}$ drops to $74.2\%$ and $80.4\%$. In practical terms, at 95\% confidence, we expect $\mathcal{S}_{\rm new}$ to be insufficient for fewer than $\sim 30$ out of $10^6$ randomly drawn systems at the target accuracies. A larger validation set would tighten this bound. Additionally, we emphasize that these statistics apply to the full domain. Coverage is lower within the subregions that maximize mode content.

\begin{figure}[!tbp]
    \centering
    \includegraphics[width=0.9\columnwidth]{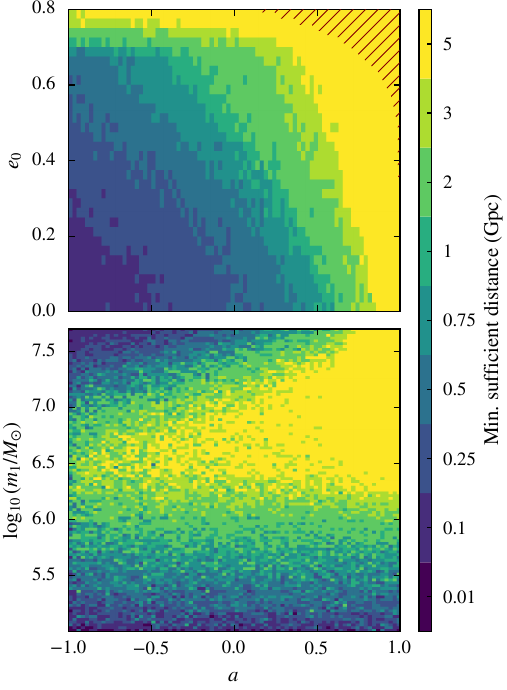}
    \caption{Analogous to Fig.~\ref{fig:param_coverages}, the binned parameter space coverage for the LISA PSD over varying luminosity distance, using the old mode set, $\mathcal{S}_{\rm old}$.}
\label{fig:old_modal_range_parameter_space_coverage}
\end{figure}

For comparison, Fig.~\ref{fig:old_modal_range_parameter_space_coverage} shows the binned LISA PSD coverage of $\mathcal{S}_{\rm old}$, which should be contrasted with panels (c) and (d) of Fig.~\ref{fig:param_coverages}. For most prograde systems with $e_0 \gtrsim 0.3$, $\mathcal{S}_{\rm old}$ is only sufficient down to $d_L^{\min} \simeq 0.5\,\mathrm{Gpc}$, while for $e_0 \gtrsim 0.65$ or $a \gtrsim 0.35$ it is insufficient even at $d_L^{\min} \simeq 1\,\mathrm{Gpc}$. Unlike for $\mathcal{S}_{\rm new}$, these failures extend across most of the mass range, $3 \times 10^5\,M_\odot \lesssim m_1 \lesssim 5 \times 10^7\,M_\odot$, peaking for $m_1 \gtrsim 10^6\,M_\odot$ at high spin.

\subsection{Waveform comparison with the previous mode set}
\label{sec:results.old-vs-new}

The sufficiency test tells us where a mode set lacks modes; we now quantify how much those missing modes change the waveform. We generate $5{,}000$ waveform pairs, one with each mode set, at $d_L = 1\,\mathrm{Gpc}$, with parameters drawn uniformly within the bounds of Table~\ref{tab:global_parameter_bounds}, but with the further restrictions
\begin{subequations}\label{eq:parameter-bounds-mismatch}
\begin{align}
    0.1 &\leq \delta p_{\min} \leq 7.0, 
    \\
    0.45\pi &\leq \theta \leq 0.55\pi, 
    \\
    10^5 &\leq m_1/M_\odot \leq 4\times10^7, 
\end{align}
\end{subequations}
where this time $p_0 = p_{\min}(a, e_0) + \delta p_{\min}$, with $p_{\min}$ the minimum semi-latus rectum on the trajectory grid, and where we set the upper limit on the trajectory duration as $T_{\max}=5 \, \mathrm{yr}$. Note that $\delta p_{\rm min}$ is measured from the minimum grid value $p_{\rm min}(a,e_0)$, rather than from the $T=0.1$ yr surface used to define $\delta p_0$ in Eq.~\eqref{eq:interpolated_p0}. Because waveform generation is much more expensive than just performing mode selection, these bounds focus on the strong-field, near-edge-on systems where mode truncation matters most: limiting $\delta p_{\min}$ and $\theta$ removes uninformative samples at large separations and face-on inclinations, while limiting $m_1 \leq 4\times10^7\,M_\odot$ removes systems with negligible SNR. Both waveforms are built from the same interpolated amplitudes (Sec.~\ref{sec:extended-modal-space.expanding-the-set}) and differ only in their mode content, so their mismatch isolates the effect of mode truncation from amplitude interpolation error. For $h_{\cal S_{\rm old}}$, we use the modes of Eq.~\eqref{eq:mode_bound_current} with $l-\vert m \vert \leq 4$ modes, since the omitted $l-\vert m \vert > 4$ contribute negligibly. 
We compare each pair, which we denote $h_{\cal S_{\rm old}}$ and $h_{\cal S_{\rm new}}$, through the mismatch \cite{Owen:1995tm}
\begin{equation}\label{eq:waveform_mismatch}
\mathcal{M}(h_{\cal S_{\rm old}}, h_{\cal S_{\rm new}}) = 1 - \frac{( h_{\cal S_{\rm old}} | h_{\cal S_{\rm new}} )}{\sqrt{( h_{\cal S_{\rm old}} | h_{\cal S_{\rm old}} )( h_{\cal S_{\rm new}} | h_{\cal S_{\rm new}} )}},
\end{equation}
where $( \cdot | \cdot )$ denotes the noise-weighted inner product using the LISA PSD (see App.~\ref{app:relating-the-waveform}). 

\begin{figure}[tbp]
  \includegraphics[width=0.93\columnwidth]{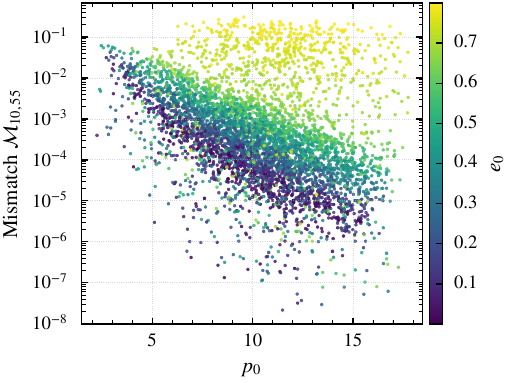}
  \caption{Waveform mismatch between the old and new mode sets, $\cal S_{\rm old}$ and $\cal S_{\rm new}$, using LISA PSD weighting, for a representative set of parameter samples. Mismatches grow with increasing initial eccentricity $e_0$ and decreasing initial semi-latus rectum $p_0$, highlighting, respectively, the impact of the truncated radial $n$-mode and spherical $l$-mode content in $\cal S_{\rm old}$.}
  \label{fig:mismatch-new-vs-old-modes}
\end{figure}

\begin{figure}[htbp]
  \includegraphics[width=0.93\columnwidth]{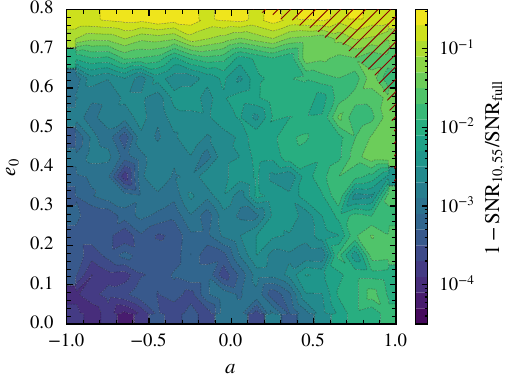}
  \caption{The fractional difference of the LISA PSD weighted SNR values between the old and new mode sets, $1-\rho_{\rm old}/\rho_{\rm new}$, for a representative set of parameter samples. Red hatching has the same meaning as in Fig.~\ref{fig:param_coverages}. The differences indicate maximum SNR losses on the order of $\sim 30\%$ at high initial eccentricities $e_0$, and $\sim 5\%$ for high primary spins $a$. }
  \label{fig:snr_ratio_old_new_waveform}
\end{figure}

The results are plotted in Fig.~\ref{fig:mismatch-new-vs-old-modes}. The mismatch between the two mode sets grows with increasing $e_0$ and decreasing $p_0$. For $e_0 \gtrsim 0.75$, mismatches reach $\mathcal{M} \sim 0.3$, driven by the difference in the radial mode content of the two sets, from $|n|_{\max} = 55$ to $183$. For $p_0 \lesssim 4$, which is only accessible at high prograde spin, mismatches reach up to $\mathcal{M} \simeq 6 \times 10^{-2}$, driven by the difference in spherical harmonic content, from $l_{\max} = 10$ to $24$. If we use the conservative condition of Eq.~\eqref{eq:indist-criterion}, a mismatch of $6 \times 10^{-2}$ no longer satisfies indistinguishability for $\rho \gtrsim 9.1$. Using $\mathcal{S}_{\rm old}$ in these regions could therefore bias parameter estimation \cite{Flanagan:1997sx, Lindblom:2008cm}.


From the waveforms, we also compute the squared LISA PSD weighted SNRs $\rho_{\rm old/new}^2 = ( h_{\cal S_{\rm old/new}} | h_{\cal S_{\rm old/new}} )$ at $d_L = 1 \, \mathrm{Gpc}$. In Fig.~\ref{fig:snr_ratio_old_new_waveform}, we plot the fractional SNR deficit incurred by $\mathcal{S}_{\rm old}$, $1-\rho_{\rm old}/\rho_{\rm new}$, as a function of $e_0$ and $a$. This estimates how much SNR is lost by using the old mode set in different regions of parameter space. The deficit reaches $\sim 30\%$ at high eccentricities ($\approx 50\%$ in $\rho^2$) and up to $\sim 5\%$ at high spins ($a \gtrsim 0.9$, for $e_0 \lesssim 0.6$). 
For $a \lesssim 0.65$ and $e_0 \lesssim 0.6$, the deficit is $\lesssim 2\%$ (typically $\sim 10^{-4}$). Outside this region, including additional modes in the model leads to a discernible increase in SNR. We find that the largest ratios, $\rho_{\rm new}/\rho_{\rm old} \geq 1.3$ (up to $1.43$), occur for $e_0 \gtrsim 0.78$ and $m_1 \gtrsim 2\times10^7\,M_\odot$, but these systems have $\rho_{\rm new} \lesssim 2$ and are far from detectable at 1 Gpc. Systems with $\rho_{\rm new} \gtrsim 10$ gain at most $\sim 10\%$ ($\rho_{\rm new}/\rho_{\rm old} \lesssim 1.1$). Such a gain can still matter near threshold: in one example, $\rho_{\rm old} \simeq 9.8$ increases to $\rho_{\rm new} \simeq 10.2$, crossing a nominal detection threshold of $\bar{\rho} = 10$ (5 of $\sim 5{,}000$ sampled systems cross this threshold). Overall, we do not expect the loss of power to invalidate previous EMRI SNR estimates made with $\mathcal{S}_{\rm old}$, except, potentially, at high eccentricities and high spins.

\subsection{Regions of insufficient mode content}
\label{sec:results.restricted}

We now examine the previously mentioned region of insufficient mode content ($a \gtrsim 0.95$, $p_0 \lesssim 10$, $m_1 \gtrsim 3\times 10^6\,M_\odot$, and $e_0 \gtrsim 0.75$), where $\mathcal{S}_{\rm new}$ still struggles to provide sufficient mode coverage at our target thresholds. First we consider the impact of $l$-mode truncation (Sec.~\ref{sec:l-mode-truncation}), then $n$-mode truncation (Sec.~\ref{sec:results.restricted.n-indices}). We then highlight how this region of insufficient mode content is impacted by the primary mass (Sec.~\ref{sec:results.restricted.primary_mass}) and secondary mass (Sec.~\ref{sec:results.restricted.secondary_mass}) of the system.

\subsubsection{Analyzing $l$-mode truncation}
\label{sec:l-mode-truncation}

At high spin and high primary mass, $a \gtrsim 0.96$ and $\log_{10}(m_1 / M_{\odot}) \gtrsim 6.8$, $\mathcal{S}_{\rm new}$ is only sufficient down to $\kappa \simeq 10^{-3}$ and $d_L^{\min} \simeq 5\,\mathrm{Gpc}$ (Fig.~\ref{fig:param_coverages}). The truncation at $l_{\max}=24$ also appears in Fig.~\ref{fig:mode_occurrences} as a discontinuous drop in the $n$-mode content between $l=23$ and $l=24$. Because the power decays with increasing $l$, the mode-selection procedure of Eq.~\eqref{eq:mode_selection} selects lower-$l$ modes first. With the total power underestimated by the missing $l > 24$ modes, the selection stops early and drops the weakest, but still relevant, $l = 24$ modes. Prograde systems are affected most, while retrograde systems ($a < 0$) are largely unaffected, because a prograde secondary spends more orbital cycles deep in the strong field, where higher harmonics accumulate power [Eq.~\eqref{eq:mode_power}].

\begin{figure*}[tbp]
  \includegraphics[width=0.9\textwidth]{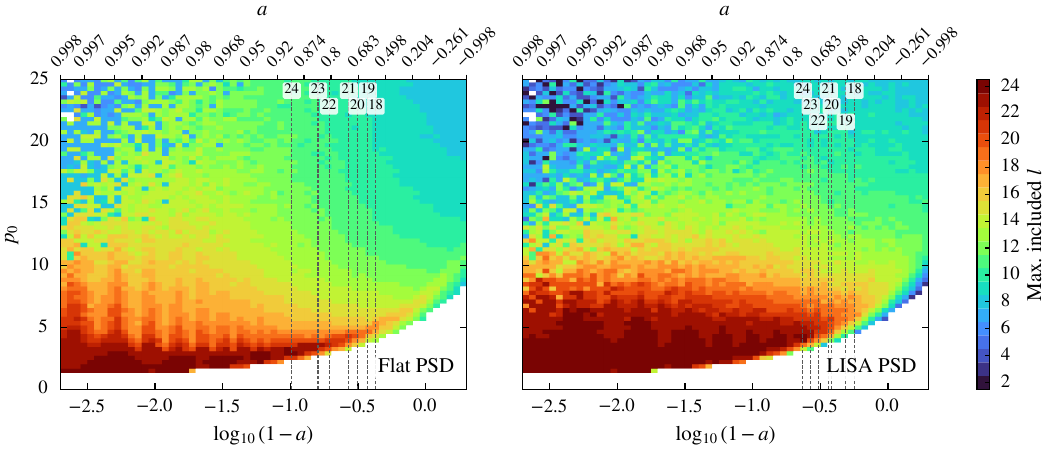}
  \caption{The binned maximum $l$-index reached as a function of $\log_{10}(1-a)$ and $p_0$, for both the flat and LISA weighted PSD curves. The illustrated space is binned into grid cells. Each cell is colored by the maximum $l$-index selected across all parameter samples lying within that binned cell. Dashed vertical lines mark the minimum spin at which each $l \geq 18$ is first selected; the maximum value of $l_{\max} = 24$ is first reached at $a \simeq 0.89$ and $a \simeq 0.76$ in the flat and LISA PSD cases, respectively. The full values are given in Table~\ref{tab:min_spin_l_indices}. We select modes with thresholds $\kappa = 10^{-5}$ and $d_L^{\rm min}=0.25 \, \mathrm{Gpc}$ for the flat and LISA PSD curves, respectively. }
  \label{fig:maximum_l_index}
\end{figure*}

\begin{table}[btp]
  \centering
  \caption{Minimum dimensionless spin values $a$ at which specific $l$-indices are selected from the exploratory parameter samples, shown for all primary masses and filtered to $m_1 \leq 10^7\,{M}_\odot$. We select modes with $\kappa = 10^{-5}$ and $d_L^{\min}=0.25 \, \mathrm{Gpc}$ for the flat and LISA PSD curves, respectively. The values in the columns for ``all'' parameters correspond to the vertical lines of Fig.~\ref{fig:maximum_l_index}.}
  \label{tab:min_spin_l_indices}
  \sisetup{table-format=1.4, table-number-alignment=center}
  \setlength{\tabcolsep}{7pt}
  \renewcommand{\arraystretch}{1.25}
  \begin{tabular}{
      S[table-format=2.0]
      S S
      S S
    }
    \toprule
    & \multicolumn{2}{c}{Flat} & \multicolumn{2}{c}{LISA} \\
    \cmidrule(lr){2-3}\cmidrule(lr){4-5}
    & \multicolumn{2}{c}{Spin value $a$} & \multicolumn{2}{c}{Spin value $a$} \\
    \cmidrule(lr){2-3}\cmidrule(lr){4-5}
    {$l$} & {All} & {$m_1 \leq 10^7\,{M}_\odot$}
          & {All} & {$m_1 \leq 10^7\,{M}_\odot$} \\
    \midrule
    18 & 0.5725 & 0.6286 & 0.4325 & 0.6112 \\
    19 & 0.6258 & 0.6850 & 0.5121 & 0.6747 \\
    20 & 0.6874 & 0.7290 & 0.6158 & 0.7498 \\
    21 & 0.7291 & 0.8037 & 0.6339 & 0.8386 \\
    22 & 0.8063 & 0.8131 & 0.6942 & 0.8706 \\
    23 & 0.8398 & 0.8517 & 0.7312 & 0.8957 \\
    24 & 0.8976 & 0.9353 & 0.7648 & 0.9646 \\
    \bottomrule
  \end{tabular}
\end{table}

To better understand this behavior, in Fig.~\ref{fig:maximum_l_index} we plot the maximum selected $l$ as a function of $a$ and $p_0$ at the target thresholds ($\kappa = 10^{-5}$ and $d_L^{\rm min}=0.25$ Gpc). Modes with $l \gtrsim 16$ only appear for systems with initial separations near the separatrix at low spin, but spread over a broad range of $p_0$ as $a \to 1$. More generally, we see that $l \gtrsim 20$ requires $p_0 \lesssim 10$. Table~\ref{tab:min_spin_l_indices} lists the minimum spin at which each $l \geq 18$ is first selected. Over all samples, $l = 18$ first appears at $a \simeq 0.573$ (flat PSD) and $0.433$ (LISA PSD), and $l = 24$ at $a \simeq 0.898$ and $0.765$, so high harmonics are needed even at moderate spins. These values appear at the most massive primaries. When we restrict to $m_1 \leq 10^7\,M_\odot$, $l = 24$ is first reached only at $a \simeq 0.935$ (flat PSD) and $0.965$ (LISA PSD). In this case, the critical spin value is first reached by the flat PSD instead of the LISA PSD, a discrepancy arising due to the coloring of the LISA PSD, which we discuss in Sec.~\ref{sec:results.restricted.primary_mass}. The right-hand panels of Fig.~\ref{fig:param_coverages}, which plot the minimum sufficient thresholds and distances as functions of primary spin and mass, reflect the same trends. 

Therefore, we find that within this region of insufficient mode content, $l_{\max} = 24$ may still limit the accuracy of the model. Tentative estimates suggest that $l_{\max} \simeq 30$ or higher may be required to meet our threshold targets for both the flat and LISA PSDs. We obtain these estimates by fitting an exponential decay to the maximum mode power per $l$ for each sample, extrapolating to $l = 60$, and identifying the highest $l$ at which a mode would be selected by Eq.~\eqref{eq:mode_selection}, using a similar extrapolation of the total power per $l$ to estimate the total power. However, while this higher mode content may be needed for improved waveform mismatches, it may not be needed for unbiased parameter estimation. Further studies are required to understand the information contained in these higher harmonics and their impact on the posterior distribution during parameter inference.

\subsubsection{Analyzing $n$-mode truncation}\label{sec:results.restricted.n-indices}

The $n$-indices of $\mathcal{S}_{\rm new}$ span $-157 \leq n \leq 183$, more than three times the previous bound $|n| \leq 55$, which is sufficient to remove the Gibbs ringing in Fig.~\ref{fig:gibbs-ringing}. However, for $e_0 \gtrsim 0.75$ the selected modes already reach the edges of the $n$-range, so $\mathcal{S}_{\rm new}$ is only sufficient for $\kappa \gtrsim 10^{-4}$ (flat PSD) and $d_L^{\min} \gtrsim 0.5\,\mathrm{Gpc}$ (LISA PSD) in panels (a) and (c) of Fig.~\ref{fig:param_coverages}. Since the peak of the $n$-spectrum scales as $(1-e)^{-3/2}$ \cite{Peters:1963ux}, the required range of radial harmonics diverges as $e \to 1$, and eccentricities $e > 0.8$ will require either more modes or an alternative approach to waveform generation. Therefore, we expect $\mathcal{S}_{\rm new}$ to capture a decreasing fraction of the signal power as eccentricity increases.

\subsubsection{Analyzing dependence on primary mass}\label{sec:results.restricted.primary_mass}

\begin{figure*}[tbp]
  \includegraphics[width=0.9\linewidth]{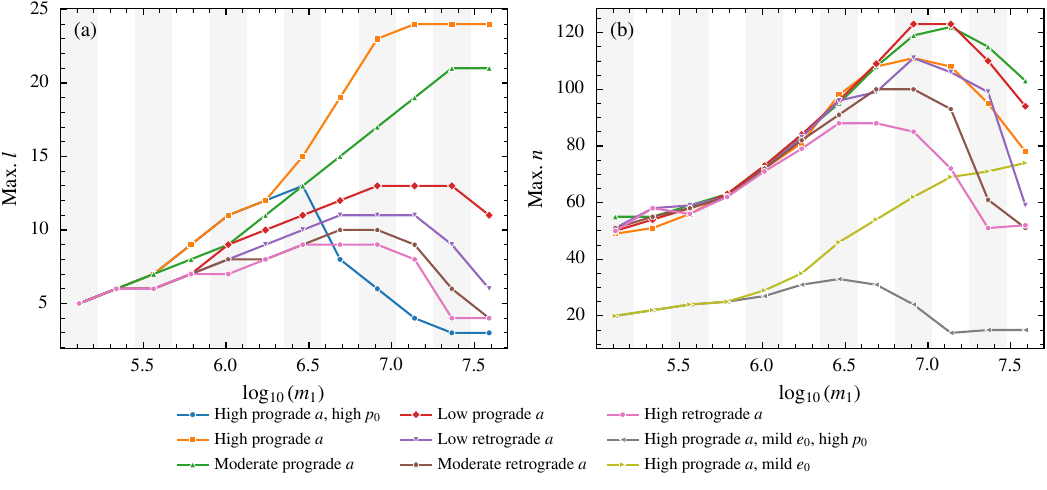}
\caption{Variation of the maximum $l$-index (panel a) and maximum $n$-index (panel b) over primary mass bins, for representative subregions of parameter space. For each mass bin, the maximum index across all inspiral trajectories within a subregion is taken as the conservative representative value, assuming LISA PSD weighting at $d_L^{\min} = 1.0\,\mathrm{Gpc}$.
The subregions are defined by: \textit{high prograde} $a$: $0.95 \leq a \leq 0.998$; \textit{moderate prograde} $a$: $0.35 \leq a \leq 0.85$; \textit{low prograde} $a$: $0 \leq a \leq 0.35$; \textit{low retrograde} $a$: $-0.35 \leq a \leq 0$; \textit{moderate retrograde} $a$: $-0.75 \leq a \leq -0.35$; \textit{high retrograde} $a$: $-0.998 \leq a \leq -0.75$; \textit{mild} $e_0$: $0.35 \leq e_0 \leq 0.65$; \textit{high} $p_0$: $p_0 \geq 12$. The mild-$e_0$ subregions are shown in panel (b) only.
Only high-prograde-spin systems with close inspiral separations retain consistent $l$-index growth over primary mass, while maximum $n$-index values generally peak near $m_1 \simeq 10^{7}\,{M}_\odot$ before declining, consistent with the SNR trends over primary mass (see Fig.~\ref{fig:snr_vs_m1_waveforms}).}
  \label{fig:variation_over_m1_bins}
\end{figure*}

\begin{figure}[htbp]
    \centering
    \includegraphics[width=0.93\columnwidth]{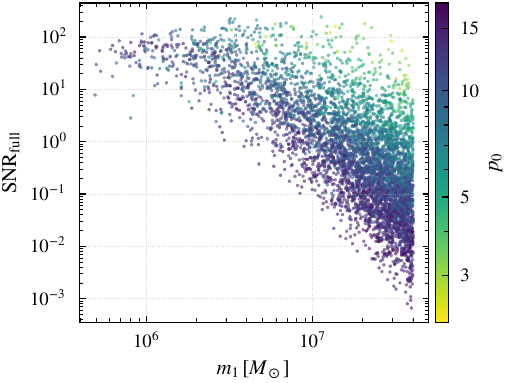}
    \caption{The waveform-calculated LISA PSD weighted SNR values as a function of primary mass, colored by initial semi-latus rectum, $p_0$. The maximal values increase over primary mass to a peak near $m_1 \simeq 10^{7} M_\odot$, before declining steadily at extremely high primary masses. Here, $\mathrm{SNR}_{\rm full}$ is the SNR of the full generated waveform.}
    \label{fig:snr_vs_m1_waveforms}
\end{figure}

Fig.~\ref{fig:variation_over_m1_bins} shows the maximum $l$- and $n$-indices in bins of primary mass for several subregions of parameter space. Here we use the LISA PSD at $d_L^{\min} = 1\,\mathrm{Gpc}$, a typical EMRI distance \cite{Babak:2017tow} at which the truncation limits are less binding, so that the trends with $m_1$ are clearer. The mode content grows steadily for $10^5\,M_\odot \lesssim m_1 \lesssim 10^6\,M_\odot$ and then levels off at a mass that depends on the subregion. Only systems with high spin, $a \gtrsim 0.95$, and small separations, $p_0 \lesssim 10$, keep growing in $l$ up to the highest masses; for $p_0 \geq 12$, the maximum $l$ declines beyond $m_1 \simeq 3\times10^6\,M_\odot$. The maximum $n$ peaks at $6.5 \lesssim \log_{10}(m_1/M_\odot) \lesssim 7.0$, with higher spins raising this peak and shifting it to larger $m_1$, and declines beyond $m_1 \simeq 10^7\,M_\odot$ as the indistinguishability criterion relaxes the threshold and removes the weakest modes.

Two effects drive this growth. First, the inspiral duration at fixed $p_0$ grows rapidly with $m_1$ (as $m_1^2/m_2$), so our minimum duration of $T = 0.1\,\mathrm{yr}$ allows heavier primaries to start at smaller $p_0$. The secondary then spends more time deep in the strong field, where higher harmonics are excited \cite{Finn:2000sy}. Second, mode frequencies scale inversely with $m_1$ \cite{Schmidt:2002qk, Barack:2003fp}. The LISA PSD rises below $f \sim 10^{-3}\,\mathrm{Hz}$ and above $f \sim 10^{-1}\,\mathrm{Hz}$. For $m_1 \gtrsim 10^7\,M_\odot$, the $(l,m) = (2,2)$ modes, which sit at the lowest frequencies, fall on the rising low-frequency side and are suppressed more than higher harmonics, so the higher $n$ and $|m|$ (and thus $l=|m|$) harmonics are preferentially selected. For $m_1 \simeq 10^5\,M_\odot$ the opposite holds, and fewer modes are selected than with a flat PSD. We illustrate this in App.~\ref{app:relative-mode-strength}.

The same effect shapes the SNR, shown in Fig.~\ref{fig:snr_vs_m1_waveforms}. As $m_1$ increases, the spread of SNR values broadens, and its upper envelope peaks near $m_1 \simeq 10^7\,M_\odot$ before falling as the quadrupole moves into the noisier low-frequency band, matching the turnover in Fig.~\ref{fig:variation_over_m1_bins}. Fig.~17 of Ref.~\cite{chapman2025efficient} shows a similar peak near $m_1 \sim 2\times10^6\,M_\odot$ for highly spinning systems with $T = 2\,\mathrm{yr}$, though our shorter minimum duration shifts the peak toward $m_1 \sim 10^7\,M_\odot$. Caution is therefore warranted when using the new mode set for $m_1 \gtrsim 3\times10^6\,M_\odot$, and we do not recommend it beyond $m_1 \simeq 5\times10^7\,M_\odot$. 

\subsubsection{Analyzing dependence on secondary mass}\label{sec:results.restricted.secondary_mass}

The secondary mass primarily affects mode selection through the SNR, and therefore has its strongest influence on mode selection when using the LISA PSD. For the flat PSD, the mean secondary mass of insufficient samples, $\hat{m}_2 \simeq 38\,M_\odot$, matches the mean over all samples, $\hat{m}_2 \simeq 39\,M_\odot$. For the LISA PSD, insufficient samples skew toward heavier secondaries as $d_L^{\min}$ increases: their mean rises from $\hat{m}_2 \simeq 47\,M_\odot$ at $d_L^{\min} = 0.01\,\mathrm{Gpc}$ to $\hat{m}_2 \simeq 75\,M_\odot$ at $d_L^{\min} = 2\,\mathrm{Gpc}$, and their minimum from $10\,M_\odot$ to $34\,M_\odot$. At $d_L^{\min} = 5\,\mathrm{Gpc}$, only a single sample, with $m_2 = 99.5\,M_\odot$, remains insufficient. Since these statistics come from the non-uniform exploratory samples, the trends are illustrative rather than quantitative. Moreover, secondaries of $\sim 100\,M_\odot$ lie at the upper end of the expected population, with LVK observations favoring $m_2 \sim 10$--$35\,M_\odot$ \cite{KAGRA:2021duu, Farah:2023swu}. For such typical secondaries fewer systems are insufficient, so our LISA PSD estimates are conservative.

\section{Model limitations and systematics}
\label{sec:limitations}

We now summarize the main sources of systematic error in this analysis and, where possible, estimate their effect. We first analyze in Sec.~\ref{sec:limitations.truncation} the impacts of early mode truncation on the estimated total power and resultant mode selection, defining an effective threshold value $\kappa_{\rm eff}$ that saturates at $\sim 10^{-5}$, for $\kappa < 10^{-5}$. In Sec.~\ref{sec:limitations.domain} we highlight the bounds of the sampled parameter space and how this impacts the interpretation of our results, particularly when using the model outside the parameter domain tested in this work. The effects of the amplitude grid density are then discussed in Sec.~\ref{sec:limitations.grid}, where we quantify worst-case mismatch values for various $p - p_{\rm sep}$ separations, as well as the memory footprints of the various amplitude grids. Section \ref{sec:limitations.snr} comments on the effects of the effective SNR calculation used instead of the waveform SNR, assessing its performance as a reliable proxy. We relate this to our overall use of the indistinguishability criterion as a guideline for waveform accuracy and highlight the potential shortfalls of this approach. Finally, in Sec.~\ref{sec:limitations.trajectory} we discuss the impact of a limited trajectory grid, which restricts small $p_0$ values at high spin, $a$, and initial eccentricity, $e_0$.

\subsection{Mode truncation and total-power estimation}
\label{sec:limitations.truncation}

Because $\mathcal{S}_{\rm new}$ was itself built as a union of modes selected from $\mathcal{S}_{\rm ext}$, mode selection on $\mathcal{S}_{\rm new}$ underestimates the total power and stops early. In the worst case, the discarded modes make up $1 - (1-10^{-5})^2$ of the total signal power at each point in parameter space when using a $\kappa=10^{-5}$ threshold cut for the flat PSD. This presents a fundamental floor to the utility of $\kappa$. For example, as we show in App.~\ref{app:relating-the-waveform}, discarding this power contribution raises a requested mode-selection threshold of $\kappa = 10^{-5}$ to an \emph{effective} threshold of $\kappa_{\rm eff} \simeq 2 \times 10^{-5}$, where $\kappa_{\rm eff}$ is an estimate of the mode-selection threshold value one would need to apply to $\mathcal{S}_{\rm ext}$ to recover the same selected modes. For stricter $\kappa$ values, $\kappa_{\rm eff}$ saturates at $\sim 10^{-5}$, highlighting the fundamental accuracy floor of the model due to mode truncation. This however is not a global floor. It instead depends on how much mode content is left unmodeled at each point in parameter space. Thus $\kappa_{\rm eff} \simeq 2 \times 10^{-5}$ presents an overly conservative upper bound for a majority of parameter space.

\subsection{Parameter-space domain}
\label{sec:limitations.domain}

We also emphasize that in this work we restricted our sampling to $e_0 \leq 0.8$. Because the required $n$-range diverges as $e \to 1$ (Sec.~\ref{sec:results.restricted.n-indices}), $\mathcal{S}_{\rm new}$ will not capture the full mode content at $e_0 > 0.8$, and Gibbs ringing like that in Fig.~\ref{fig:gibbs-ringing} may reappear. We also restricted $m_1 \lesssim 5\times10^7\,M_\odot$. Although the SNR is small beyond this mass, the coloring of the LISA PSD still favors higher harmonics, so modes with $l > 24$ may be selected if they were available. Finally, we restricted the inspiral duration to $T \in [0.1, 10]\,\mathrm{yr}$. The lower bound limits the time spent in the strong field, and therefore the selection of the highest-$l$ and most negative-$n$ modes, while the upper bound caps the accumulated SNR and therefore the strictest LISA PSD threshold. Some trajectories are also truncated at $T = 10\,\mathrm{yr}$ before reaching the strong field. This bound is, however, more than double the nominal $4.5$-year LISA mission \cite{LISA:2017pwj, LISA:2022yao, LISA:2024hlh}.

\subsection{Amplitude interpolation grid}
\label{sec:limitations.grid}

The downsampled amplitude grids of Sec.~\ref{sec:extended-modal-space.expanding-the-set} introduce interpolation error, which we quantify in App.~\ref{app:interp-error} by comparing our interpolant with that of Ref.~\cite{chapman2025efficient} at the grid nodes removed by downsampling. We find that downsampling the outer grid in $Z$ (which is related to $a$) leads to negligible error. The maximum error in any mode is $\lesssim 2 \times 10^{-3}$ of the peak mode, and the mode-summed mismatch of Eq.~\eqref{eq:mode-mismatch} is $\lesssim 6 \times 10^{-6}$ everywhere. Downsampling the inner grid in $u$ (which is related to $p-p_{\rm sep}$), however, has a larger impact. For $e \leq 0.8$, the median mismatch is $\sim 10^{-7}$, but the worst-case mismatch is $\sim 10^{-1}$ overall, $\sim 2 \times 10^{-2}$ for $p - p_{\rm sep} \geq 0.1$, and $\sim 3 \times 10^{-3}$ for $p - p_{\rm sep} \geq 0.5$ (Table~\ref{tab:interp-error}). Away from the separatrix, these worst cases come from near-extremal spins; for $a \leq 0.99$, the worst-case mismatch for $p - p_{\rm sep} \geq 0.1$ falls to $\sim 3 \times 10^{-3}$.

These errors are therefore concentrated at small separations and near-extremal spins, which overlaps the region of insufficient mode content identified in Sec.~\ref{sec:results.restricted}. The wave-like structure in the high-spin coverage of Fig.~\ref{fig:param_coverages} may therefore be related to interpolation error at small $p_0$ rather than to missing mode content alone. The waveform comparisons of Sec.~\ref{sec:results.old-vs-new} are unaffected, since both mode sets use the same interpolated amplitudes, but for the same reason they do not measure the interpolation error itself. Furthermore, our test only covers the modes shared with the original interpolant ($l \leq 10$, $|n| \leq 55$), so it does not probe the higher-$l$ and higher-$|n|$ modes that are needed most at high spin and small separations. Restoring the full inner grid ($N_u = 33$) would reduce these errors but would increase the memory footprint of $\mathcal{S}_{\rm new}$ from $4.2$~GB to $\sim 7.3$~GB.

The grid resolution also sets a numerical noise floor in the amplitude data. The resolution used in this work is sufficient to remove spurious high-$n$ modes at low to intermediate $l$, which would otherwise be selected at strict thresholds. For $\kappa \lesssim 10^{-5}$, however, mode selection may reach this noise floor, so trajectories with low integrated power, such as inspirals with large $p_0$ that do not merge within the LISA mission lifetime, may select noisy modes.

\subsection{SNR estimation and the indistinguishability criterion}
\label{sec:limitations.snr}

\begin{figure}[tbp]
    \centering
    \includegraphics[width=0.93\columnwidth]{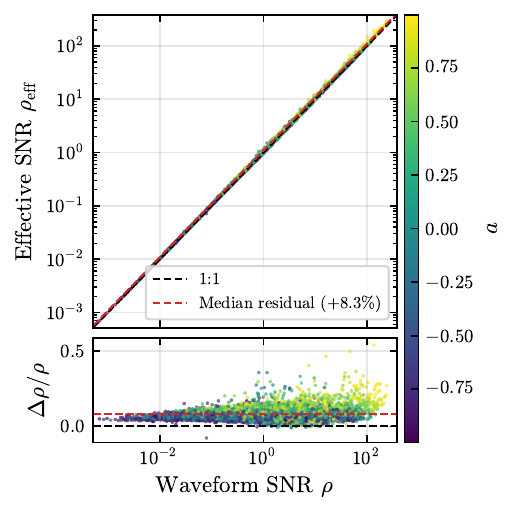}
    \caption{Comparison between the effective SNR $\rho_{\rm eff}$ from Eq.~\eqref{eq:snr-proxy} and the full time-domain waveform SNR $\rho$ (computed with a two-cycle taper) using the LISA PSD at $d_L = 1\,\mathrm{Gpc}$, for 4,908 randomly sampled sources. The lower panel shows the fractional residual $\Delta\rho/\rho = (\rho_{\rm eff} - \rho)/\rho$. The effective SNR systematically overestimates $\rho$, with a median offset of $+8\%$ (red dashed line); $68\%$ of sources lie within $6$--$12\%$ and $98\%$ within $20\%$. Neither SNR includes the LISA TDI response.}
    \label{fig:eff_SNR_vs_waveform_SNR_scatter}
\end{figure}

The LISA PSD thresholds of Eq.~\eqref{eq:kappa_from_snr} use the effective SNR $\rho_{\rm eff}$ of Eq.~\eqref{eq:snr-proxy} rather than the waveform SNR $\rho$, since generating waveforms for $\mathcal{O}(10^6)$ samples was outside the computational scope of this analysis. To test this approximation, Fig.~\ref{fig:eff_SNR_vs_waveform_SNR_scatter} compares $\rho_{\rm eff}$ with the SNR of the full time-domain waveform for 4,908 randomly sampled sources, computed with the same LISA PSD at $d_L = 1\,\mathrm{Gpc}$. Both are evaluated at identical source parameters and over the same trajectory, with waveforms truncated at plunge or after 5 years and tapered over two gravitational-wave cycles at each end to suppress spectral leakage when applying the Fourier transform. Neither SNR includes the LISA instrument response, so this comparison tests the accuracy of the mode-power approximation rather than the full LISA SNR. We find that the effective SNR systematically overestimates the waveform SNR, with a median offset of $+8\%$, with $68\%$ of samples between $+6\%$ and $+12\%$ and $98\%$ within $20\%$. The residual grows mildly with SNR and is largest for prograde orbits about rapidly rotating primaries. This overestimate is somewhat expected, since Eq.~\eqref{eq:mode_power} assumes all modes are orthogonal, even though different $l$-modes with the same $(m,k,n)$ will share the same frequencies. Because $\kappa_{\min} \propto \rho_{\rm eff}^{-2}$, this overestimate leads to thresholds $\kappa_{\min}$ $\sim 15\%$ stricter than required, so the effective SNR is a reliable and slightly conservative estimate for SNR-based mode selection.

The minimum distance $d_L^{\min} = 0.25$~Gpc therefore maps only approximately onto the indistinguishability criterion of Eq.~\eqref{eq:indist-criterion}, with three competing effects leading to corrections of order 10--30\%. First, because $\rho_{\rm eff}$ overestimates $\rho$ by $\sim 8\%$, mode selection at $d_L^{\min} = 0.25$~Gpc is equivalent to selecting modes for a source at $d_L \simeq 0.23$~Gpc. Second, $\kappa$ approximates the mismatch only if the modes are orthogonal (App.~\ref{app:relating-the-waveform}). In practice, $\mathcal{M}$ exceeds $\kappa$ by at most a factor of $\sim 1.6$ for $99\%$ of the systems in Fig.~\ref{fig:mismatch-vs-threshold}. Combined with the SNR overestimate, the criterion is then strictly met for $d_L \gtrsim 0.29$~Gpc. Truncating the mode set can further raise the effective threshold to $\kappa_{\rm eff} \simeq 2\kappa$ (Sec.~\ref{sec:limitations.truncation}), which would shift this bound to $\sim 0.4$~Gpc in the worst case. Third, our choice of $D = 8$ assumes no optimization over extrinsic parameters or phases. Optimizing over these would reduce the space to the $D = 5$ intrinsic parameters, with $\chi^2_5(1-0.683) = 5.89$, raising the distance thresholds by at most a factor of $\sqrt{10/5.89} \approx 1.3$, since the optimized mismatch would also be smaller. The distance thresholds presented in this work should therefore be taken as approximate. We also emphasize that the indistinguishability criterion is sufficient but not necessary for unbiased parameter estimation~\cite{Thompson:2025hhc}, so fewer modes may suffice in practice.

We also note that higher-mode content may be largely orthogonal to the waveform derivatives $\partial_i h$, since these modes oscillate at frequencies distinct from those of the dominant modes. In that case, neglecting them increases the mismatch and reduces the recovered SNR without substantially biasing the inferred parameters, because only the component of the waveform error projected onto $\partial_i h$ shifts the maximum-likelihood estimate~\cite{Cutler:2007mi}. Full parameter inference would provide further insight into a meaningful choice of $\chi^2_D$ for SNR-based mode selection. Future work should assess the information content of higher modes before adding them to the model, particularly given the substantial memory footprint required to store and model the expanded mode set.

\subsection{Trajectory grid}
\label{sec:limitations.trajectory}

At high spins and eccentricities, the smallest $p_0$ on the FEW trajectory grid does not yield an inspiral as short as $T = 0.1\,\mathrm{yr}$, so our interpolated $p_0$ surface deviates from its target duration. This region, roughly $a \gtrsim 0.75$ and $e_0 \gtrsim 0.65$, extending to $e_0 \simeq 0.5$ at $a \simeq 0.998$ and to $a \simeq 0.25$ at $e_0 \simeq 0.8$, is marked by red hatching in Figs.~\ref{fig:param_coverages}, \ref{fig:old_modal_range_parameter_space_coverage}, and \ref{fig:snr_ratio_old_new_waveform}. Samples in this region have longer minimum durations than elsewhere, so the truncation indices quoted in this work may not strictly apply there. 

Furthermore, in this work we have not considered the effect of systematic errors arising from the trajectory module, \texttt{KerrEccEqFlux}. It is possible that systematic errors due to interpolation of the fluxes or errors in the underlying data at high eccentricities or at high spins and low separations could dominate over the mode content systematics on which we have focused. While this is probably not the case due to the high relative accuracy of the flux interpolation for $e \lesssim 0.8$ (see Ref.~\cite{chapman2025efficient} for more details), the interplay of amplitude and trajectory systematics should be further studied.

\section{Conclusions}
\label{sec:conclusions}

In this work, we assessed the mode content of the FEW eccentric equatorial model, \texttt{FastKerrEccentricEquatorialFlux}. Its current mode set, $\mathcal{S}_{\rm old}$, contains $6{,}993$ modes with $l \leq 10$ and $|n| \leq 55$. We showed that these bounds are insufficient for mode thresholds $\kappa = 10^{-5}$ (flat PSD) luminosity distances $d_L^{\min} = 0.25\,\mathrm{Gpc}$ (LISA PSD) at high eccentricities, high spins, small separations, and high primary masses. We then constructed a new mode set, $\mathcal{S}_{\rm new}$ (Fig.~\ref{fig:containment-modes-tall}), of $11{,}206$ modes, which extends to $l_{\max} = 24$, retains only $l - |m| \leq 4$, and adapts the $n$-range to each $(l,m)$, giving $-157 \leq n \leq 183$. We selected these modes from $\sim 2.4\times10^6$ sampled inspirals and validated them with $110{,}000$ uniformly drawn samples over the entire parameter space defined in Table~\ref{tab:global_parameter_bounds}. 
Because of a sparser amplitude grid, $\mathcal{S}_{\rm new}$ requires $4.2\,\mathrm{GB}$ of memory, compared to $5.1\,\mathrm{GB}$ for $\mathcal{S}_{\rm old}$.

Over the domain of Table~\ref{tab:global_parameter_bounds}, $\mathcal{S}_{\rm new}$ is sufficient over more than $99.99\%$ of parameter space at both accuracy targets, compared to $91.6\%$ (flat PSD) and $96.7\%$ (LISA PSD) for $\mathcal{S}_{\rm old}$. At the waveform level, $\mathcal{S}_{\rm old}$ produces mismatches up to $\mathcal{M} \sim 0.3$ and SNR deficits up to $\sim 30\%$ at high eccentricities, $e_0 \gtrsim 0.75$, and mismatches of up to $\sim 6 \times 10^{-2}$ and SNR deficits of $\sim 5\%$ for $p_0 \lesssim 4$ at high prograde spins. Outside these regions ($a \lesssim 0.65$ and $e_0 \lesssim 0.6$), the deficits are small, $\lesssim 2\%$ (typically $\sim 10^{-4}$), so we do not expect previous SNR studies with $\mathcal{S}_{\rm old}$ to be affected except at high eccentricities or high spins.

We recommend $\mathcal{S}_{\rm new}$ for generating eccentric equatorial EMRI waveforms with FEW for $e_0 \leq 0.8$ and $m_1 \lesssim 5\times10^7\,M_\odot$. Caution is warranted in the region of insufficient mode content ($a \gtrsim 0.95$, $p_0 \lesssim 10$, and $m_1 \gtrsim 3\times10^6\,M_\odot$, together with $e_0 \gtrsim 0.75$), where we cannot guarantee that $\mathcal{S}_{\rm new}$ contains all relevant modes. Nonetheless under a uniform draw over Table~\ref{tab:global_parameter_bounds}, we expect fewer than $\sim 30$ such systems per $10^6$ (at 95\% confidence) to be missing enough mode power that the mode selection and distance thresholds $\kappa$ and $d_L^{\min}$ become bad proxies for waveform accuracy and mismatches. We also find that mode selection with $\kappa = 0$ retains on average only $\sim 40\%$ of the modes, discarding those whose power lies below floating-point error, while reproducing the full waveform to near machine precision (App.~\ref{app:relating-the-waveform}). Thus, $\kappa = 0$ may be preferred to summing every mode. The sparser amplitude grid, however, introduces amplitude-level mismatches of up to $\sim 3\times10^{-3}$ for $p - p_{\rm sep} \geq 0.1$ and $\sim 2\times10^{-4}$ for $p - p_{\rm sep} \geq 0.5$ (for $e \leq 0.8$ and $a \leq 0.99$). These errors are concentrated in the same strong-field region where $\mathcal{S}_{\rm new}$ is least reliable, and their impact on waveforms should be quantified in future investigations.

Several extensions follow from this work. The region of insufficient mode content likely requires $l_{\max} \gtrsim 30$, and eccentricities $e_0 > 0.8$ require more radial harmonics. However, while this missing mode power is needed to improve waveform mismatches, it is unclear if this missing content actually impacts parameter inference. Therefore, the information within these higher modes and their relation to parameter bias should be further investigated. The mode analysis presented in this work can also be extended to inclined orbits ($|x| < 1$), which introduces polar harmonics $k \neq 0$. Because inclined trajectories plunge at larger $p_0$, we expect equatorial orbits to bound the required $l$-content, but precession of the orbital plane concentrates power along $l = |m + k|$, increasing the number of $(l,m)$-modes needed. Finally, the FEW mode selection could also be adapted to include our proposed minimum distance threshold $d_L^{\min}$ or it could be modified to account for the power estimated to lie beyond the modeled bounds when applying the threshold, removing underestimates of the total power.


\section*{Data Availability}
\label{sec:data-availability}

The data produced in this work, along with scripts used for generating and processing these data, are available on Zenodo \cite{sheridan_2026_25016547, sheridan_2026_25066717, katz_2026_25066695}. Data generation and analysis scripts can also be found on GitHub \cite{emri_mode_analysis_repo_2026}, along with our implementation of the extended mode set within an updated version of the \FEW{} \texttt{FastKerrEccentricEquatorialFlux} model \cite{FEW_modeindices_2026, katz_2026_25066695}.

\begin{acknowledgments}

We thank Christian Chapman-Bird and Jonathan Thompson for useful discussions and feedback. ZN acknowledges the support of the ERC Consolidator/UKRI Frontier Research Grant GWModels (selected by the ERC and funded by UKRI [grant number EP/Y008251/1]).

\textit{AI usage:}
The formulation and conceptualization of the problem, derivations, calculations, and initial drafts of this manuscript were prepared entirely by the authors without the assistance of AI tools. Claude (Opus 5.5) and Gemini were used to review scripts for generating, running, and storing the parameter samples discussed in Sec.~\ref{sec:extended-modal-space.exploring-parameter-space} and App.~\ref{app:parameter-space-sweep}. These were also used in the late stages of the project to improve figure presentation, to assist with drafting and refining the final manuscript, and with checking equations. All AI products were independently verified by the authors, who take full responsibility for the accuracy and content of this paper.
\end{acknowledgments}

\appendix

\section{Relating the waveform mismatch and the mode-selection threshold}
\label{app:relating-the-waveform}

We demonstrate that the mode-selection threshold $\kappa$ provides a close approximation to the mismatch between a waveform that includes all available modes and one that includes a filtered subset of those modes. The overlap between two (complex-valued) waveforms $h_1(t)$ and $h_2(t)$
\begin{align} \label{eq:overlap}
    \mathcal{O} = \frac{\mathrm{Re}[(h_1 | h_2)]}{\sqrt{(h_1 | h_1)(h_2 | h_2)}},
\end{align}
is defined in terms of the noise-weighted inner product
\begin{align}
    (a | b) &= 2 \int_{-\infty}^\infty
    \frac{\tilde{a}(f) \tilde{b}^*(f)}{{S}_{\rm PSD}(f)}\,df,
\end{align}
where $\tilde{a}(f)$ is the Fourier transform of $a(t)$,
\begin{align}
    \tilde{a}(f) = \int_{-\infty}^\infty a(t) e^{-2\pi i f t}\, dt,
\end{align}
and ${S}_{\rm PSD}(f)$ is the reference PSD. Using the stationary phase approximation (SPA), the Fourier transform of Eq.~\eqref{eq:waveform_eq} is approximated by
\begin{align} \label{eq:SPA}
    \tilde{h}(f) = \sum_{l mkn} &\sqrt{\frac{2\pi}{\ddot{\Phi}_{mkn}[t_{mkn}(f)]}} \mathcal{A}_{l mkn}[t_{mkn}(f)]
    \\ \notag
    & \qquad \qquad \qquad \qquad \times {}_{-2}Y_{l m}(\theta,\phi) e^{i \varphi_{mkn}(f)},
\end{align}
where
\begin{align}
    \varphi_{mkn}(f) = 2\pi f t_{mkn}(f) - \Phi_{mkn}[t_{mkn}(f)]-\pi/4,
\end{align}
and $t_{mkn}(f)$ is the solution of $\dot{\Phi}_{mkn}(t) = 2\pi f$, with $\dot{x} = dx/dt$.

Now consider two signals: $h_1$, which includes all modes in the model, $(l, m, k, n) \in {\cal S}_1$, and $h_2$, which includes only a subset of those modes, $(l, m, k, n) \in {\cal S}_2 \subseteq {\cal S}_1$. If we assume that all modes are mutually orthogonal, then, recalling our definition of the mode power $P_{l mkn}$ in Eq.~\eqref{eq:mode_power}, the inner product between these two signals reduces to
\begin{align}
    (h_1 | h_2 ) &= 4\pi \sum_{(l, m, k, n) \in {\cal S}_2} \int_{-\infty}^{+\infty} \frac{|\mathcal{A}_{l mkn}(f)\, {}_{-2}Y_{l m}|^2}{\ddot{\Phi}_{mkn}(f)\, {S}_{\rm PSD}(|f|)}\, df
    \\
    & = 2 \sum_{(l, m, k, n) \in {\cal S}_2} \int_0^T \frac{|\mathcal{A}_{l mkn}(t)\, {}_{-2} Y_{l m}|^2}{ {S}_{\rm PSD} (|f_{mkn}(t)|)}\, dt
    \\
    & = 2 \sum_{(l, m \geq 0, k, n) \in {\cal S}_2} P_{l mkn} \equiv 2 P_2^{\rm tot},
\end{align}
where we have used $2\pi \dot{f}_{mkn} = \ddot{\Phi}_{mkn}$ to transform from the frequency domain to the time domain, $T$ is the duration of the signal, and we have defined $P_2^{\rm tot}$ for notational convenience. Only the modes in ${\cal S}_2$ contribute, since the additional modes in ${\cal S}_1$ have no counterpart in $h_2$. Therefore, if all modes are orthogonal, we also have $(h_2 | h_2) = 2 P_2^{\rm tot}$, while
\begin{align}
    (h_1 | h_1 ) &= 2 \sum_{(l, m \geq 0, k, n) \in {\cal S}_1} P_{l mkn} \equiv 2 P_1^{\rm tot}.
\end{align}
If ${\cal S}_2$ is selected from ${\cal S}_1$ with threshold $\kappa$ according to Eq.~\eqref{eq:mode_selection}, then
\begin{align}
    P_2^{\rm tot} = (1-\kappa)^2 P_1^{\rm tot}.
\end{align}
Inserting these relations into Eq.~\eqref{eq:overlap}, we find $\mathcal{O} = 1 - \kappa$. Therefore, $\kappa$ approximates the mismatch $\mathcal{M} = 1 - \mathcal{O}$ when the Fourier transform of the signal is well approximated by the SPA in Eq.~\eqref{eq:SPA} and the individual modes are nearly orthogonal.

\begin{figure}[tbp]
    \centering
    \includegraphics[width=0.93\columnwidth]{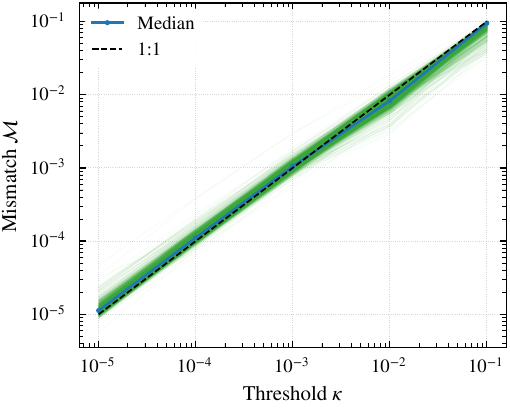}
    \caption{LISA-weighted mismatch between waveforms that include all
    available modes and waveforms filtered with the mode-selection threshold
    $\kappa$, as a function of $\kappa$.}
    \label{fig:mismatch-vs-threshold}
\end{figure}

While these assumptions do not hold exactly, in practice they are effective approximations for the signals and systems considered in this work. To test this, we compute the mismatch $\mathcal{M}$ between a time-domain waveform constructed from all of the modes in our model and a waveform constructed from the modes selected with threshold $\kappa$, for the 4,908 systems from Sec.~\ref{sec:results.old-vs-new} for which the full waveform could be generated. We approximate the frequency-domain signals with a fast Fourier transform (FFT) of the time-domain waveforms, after tapering the first and last two cycles of each waveform to suppress numerical artifacts from its abrupt start and end. (The results are unchanged when testing with tapers of varying length from 2 to 20 cycles.) As shown in Fig.~\ref{fig:mismatch-vs-threshold}, $\mathcal{M}$ closely tracks $\kappa$. For $99\%$ of systems, $\mathcal{M} \leq 1.6\,\kappa$ at every threshold $\kappa \in [10^{-5}, 10^{-1}]$, and the median ratio $\mathcal{M}/\kappa$ lies between $0.8$ and $1.1$. Only $\sim\!0.2\%$ of systems exceed $\mathcal{M}/\kappa >2$, with a worst case of $\mathcal{M}/\kappa \approx 5$. These outliers all consist of highly eccentric systems ($e_0 \gtrsim 0.7$).

We emphasize, however, that $\kappa$ estimates the mismatch between the mode-filtered waveform and a waveform that includes all \emph{modeled} modes. The accuracy of the waveform is instead quantified by its mismatch with a waveform that includes \emph{all} modes. In practice, we model enough modes that their total power $P_{\rm sum}$ (i.e., $P_1^{\rm tot}$ above) approximates the true total power of the signal, $P_{\rm true}$, to high accuracy. Nonetheless, we always neglect some power $P_{\rm cut} = P_{\rm true} - P_{\rm sum}$ carried by the modes excluded from the model.

To quantify the impact of these missing modes, we define an effective threshold $\kappa_{\rm eff}$ by replacing the total modeled power $P_{\rm sum} = \sum_{i=1}^N P_{(i)}$ in Eq.~\eqref{eq:mode_selection} with $P_{\rm true}$. Following the argument above, $\kappa_{\rm eff}$ approximates the mismatch between the mode-filtered waveform and a waveform that includes all modes. Similarly, we define $\kappa_{\rm cut}$ through $P_{\rm sum} = (1-\kappa_{\rm cut})^2 P_{\rm true}$, or equivalently $\kappa_{\rm cut} = 1 - (1 + P_{\rm cut}/P_{\rm sum})^{-1/2}$, which approximates the mismatch between a waveform that includes all modeled modes and one that includes all modes. Since the selected modes carry power $(1-\kappa)^2 P_{\rm sum} = (1-\kappa_{\rm eff})^2 P_{\rm true}$, the two thresholds are related by
\begin{equation}\label{eq:effective_kappa_equation}
    \kappa_{\rm eff} = \kappa + \kappa_{\rm cut} \left( 1 - \kappa \right).
\end{equation}
Thus, $\kappa_{\rm eff} \approx \kappa$ when $\kappa \gg \kappa_{\rm cut}$, while $\kappa_{\rm eff} \to \kappa_{\rm cut}$ as $\kappa \to 0$. Because mode selection on a truncated mode set underestimates the total power, it reaches the threshold with fewer modes than it would if all modes were available. Consequently, $\kappa_{\rm cut}$ sets a floor on the accuracy that can be achieved with a given mode set, and thresholds $\kappa < \kappa_{\rm cut}$ do not further improve the accuracy of the waveform.

\begin{figure}[tbp]
    \centering
    \includegraphics[width=0.93\columnwidth]{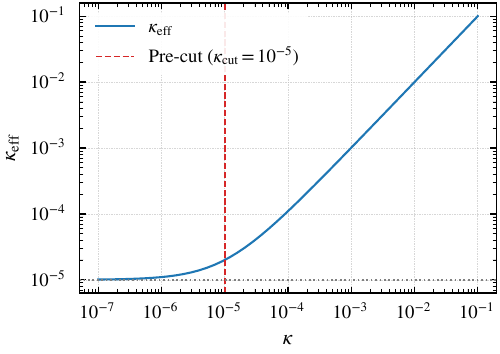}
    \caption{The effective mode-selection threshold value $\kappa_{\rm eff}$ [Eq.~\eqref{eq:effective_kappa_equation}] versus the threshold $\kappa$ applied to $\cal S_{\rm new}$ with $P_{\rm true}$ approximated by the power in $\cal S_{\rm ext}$. Because $\cal S_{\rm new}$ was extracted from $\cal S_{\rm ext}$ at $\kappa = 10^{-5}$, we set $\kappa_{\rm cut} = 10^{-5}$, leading to $\kappa_{\rm eff}$ leveling off for $\kappa_{\rm cut} \leq 10^{-5}$}
    \label{fig:eff-kappa}
\end{figure}

For the final mode set in Fig.~\ref{fig:containment-modes-tall}, we approximate $P_{\rm true}$ by the power in the extended mode set (hatched boxes in Fig.~\ref{fig:containment-modes-tall}). Since the final set was constructed from the modes selected with $\kappa = 10^{-5}$ relative to this extended set, $\kappa_{\rm cut} \lesssim 10^{-5}$ for the systems we sampled. In Fig.~\ref{fig:eff-kappa}, we plot $\kappa_{\rm eff}$ against the applied threshold $\kappa$. The two agree closely until $\kappa$ approaches $\kappa_{\rm cut}$, below which $\kappa_{\rm eff}$ levels off at $\kappa_{\rm cut} \approx 10^{-5}$. For FEW's default threshold $\kappa = 10^{-5}$, we obtain $\kappa_{\rm eff} \simeq 2 \times 10^{-5}$. The truncation of the mode set therefore at most doubles the estimated mismatch, which is comparable to the scatter between $\mathcal{M}$ and $\kappa$ in Fig.~\ref{fig:mismatch-vs-threshold}.

\begin{figure}[tbp]
    \centering
    \includegraphics[width=0.93\columnwidth]{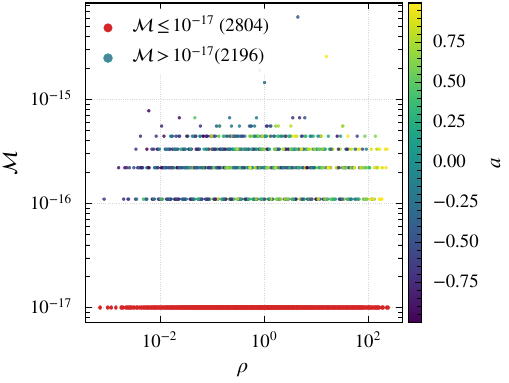}
    \caption{Mismatch between waveforms generated using the full mode content of $\mathcal{S}_{\rm new}$ and those generated with a mode-selection threshold $\kappa = 0$ applied to the same mode set, for a selection of parameter values, plotted against SNR and colored by primary spin. The mismatches lie near machine precision throughout, confirming that the weakest modes contribute negligibly to the waveform. Setting $\kappa = 0$ downselects the contributing modes from the total available, retaining on average $\sim 40\%$ of the total mode content while introducing no meaningful loss of accuracy.}
    \label{fig:mismatch-vs-snr}
\end{figure}

As a final analysis, we assess the requirement of demanding total accuracy $\mathcal{M}=0$ by comparing waveforms generated using the full mode content of $\mathcal{S}_{\rm new}$ against those generated with a mode-selection threshold $\kappa = 0$. Using the parameter samples defined in Sec.~\ref{sec:results.old-vs-new}, Fig.~\ref{fig:mismatch-vs-snr} shows that the resulting mismatches are near machine precision for the vast majority of samples. Interestingly, waveforms generated with $\kappa = 0$ retain on average only $\sim 40\%$ of the total available mode content, significantly speeding up waveform generation while preserving accuracy to machine precision. With $\kappa=0$, Eq.~\eqref{eq:mode_selection} terminates once the cumulative power equals the total up to floating-point round-off. Therefore, discarded modes carry power below floating-point error. The maximum fraction of retained modes was $\sim 96\%$, with a standard deviation of $22.5\%$ across samples, indicating that the necessary mode content is often significantly reduced from the total available.

\section{Amplitude interpolation error}
\label{app:interp-error}

\begin{figure*}[tp]
  \includegraphics[width=0.9\linewidth]{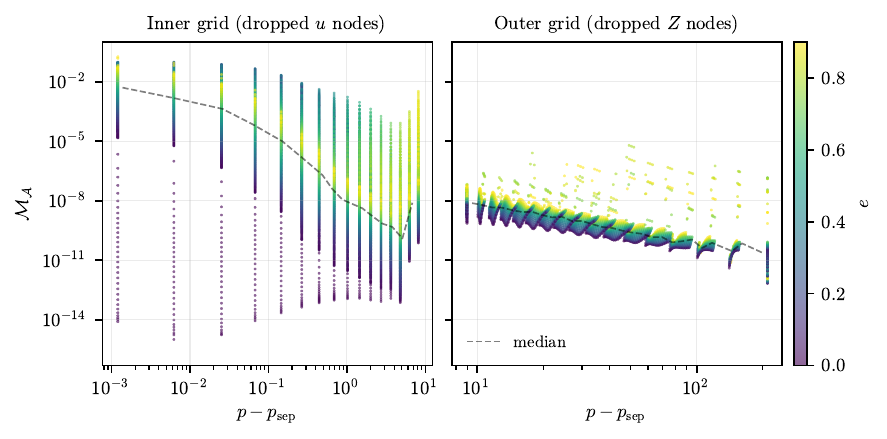}
  \caption{Point-wise mode-summed mismatch $\mathcal{M}_\mathcal{A}$ [Eq.~\eqref{eq:mode-mismatch}] between the original amplitude interpolant of Ref.~\cite{chapman2025efficient} and our downsampled interpolant, evaluated at the grid nodes removed by downsampling. Left: dropped $u$ nodes in the inner grid. Right: dropped $Z$ nodes in the outer grid. Points are colored by eccentricity $e$. Dashed black lines show the median mismatch in logarithmic bins of $p - p_{\rm sep}$. Mismatches at the level of numerical round-off are shown at $10^{-16}$.}
  \label{fig:interp-error}
\end{figure*}

We now quantify the interpolation error introduced by downsampling the amplitude grids. As described in Sec.~\ref{sec:extended-modal-space.expanding-the-set}, we use the same interpolation coordinates as Ref.~\cite{chapman2025efficient}, but remove every other node of the inner grid along $u$ and of the outer grid along $Z$. Because the original interpolant reproduces its stored amplitudes exactly at its own nodes, comparing the original and downsampled amplitudes, $\mathcal{A}^{\rm old}_{lmn}$ and $\mathcal{A}^{\rm new}_{lmn}$ (with $\mathcal{A}_{lmn} \equiv \mathcal{A}_{lm0n}$), at the removed nodes provides a direct test of our interpolation error. To quantify the cumulative mode error at each removed node, we compute the mode-summed mismatch
\begin{equation} \label{eq:mode-mismatch}
\mathcal{M}_\mathcal{A} = 1 - \frac{\mathrm{Re}\sum_{lmn} \mathcal{A}^{\rm old}_{lmn}\, \mathcal{A}^{\rm new\,*}_{lmn}}
{\sqrt{\sum_{lmn} \big|\mathcal{A}^{\rm old}_{lmn}\big|^2 \, \sum_{lmn} \big|\mathcal{A}^{\rm new}_{lmn}\big|^2}},
\end{equation}
where the sums run over the $3{,}039$ modes shared by both interpolants.\footnote{Recall shared modes are restricted to $l \leq 10$ and $|n| \leq 55$, so this test does not probe the higher-order modes added in this work.} Because the spin-weighted spherical harmonics are orthonormal and the $n$-modes are orthogonal over the radial phase, $\mathcal{M}_\mathcal{A}$ is the mismatch of the strain averaged over viewing angles and radial phase.

In Fig.~\ref{fig:interp-error}, we plot $\mathcal{M}_\mathcal{A}$ as a function of the distance from the separatrix, $p - p_{\rm sep}$, for the removed $u$ nodes of the inner grid (left panel) and the removed $Z$ nodes of the outer grid (right panel). In the outer grid, the interpolation error is negligible, with a median mismatch of $7\times 10^{-10}$ and a maximum of $6\times 10^{-6}$, while the error in any individual mode is $\lesssim 2\times 10^{-3}$ of the peak mode. In the inner grid, the mismatch grows rapidly as the orbit approaches the separatrix. For $e \leq 0.8$, the median mismatch across all removed nodes is $7\times 10^{-8}$, but it rises to $\sim 10^{-3}$ for $p - p_{\rm sep} < 0.03$. Table~\ref{tab:interp-error} lists the median and worst-case mismatch for $e \leq 0.8$ at several distances from the separatrix. Away from the separatrix, the worst cases occur at near-extremal spins: restricting to $a \leq 0.99$ reduces the maximum mismatch for $p - p_{\rm sep} \geq 0.1$ from $2.2\times10^{-2}$ to $2.6\times10^{-3}$. Including $e > 0.8$, the worst case over all removed nodes reaches $0.18$.

The largest mismatches are confined to a narrow region of orbits near the separatrix of near-extremal systems, so we expect the mismatch of a full waveform, accumulated over the inspiral, to be smaller than the worst-case values in Table~\ref{tab:interp-error}. However, high-spin, high-mass inspirals accumulate much of their power near the separatrix, which is also where $\mathcal{S}_{\rm new}$ is least reliable (Sec.~\ref{sec:results.restricted}). We therefore regard Fig.~\ref{fig:interp-error} as a bound on the point-wise interpolation error and leave a waveform-level assessment to future work. If needed, the accuracy near the separatrix can be improved by restoring the inner grid to its original density, at the cost of increasing the memory footprint from $4.2$~GB to $\sim 7.3$~GB.

\begin{table}[tbp]
  \centering
  \caption{Median and worst-case mode-summed mismatch $\mathcal{M}_\mathcal{A}$, Eq.~\eqref{eq:mode-mismatch}, between the original and downsampled inner-grid interpolants at the removed $u$ nodes with $e \leq 0.8$, as a function of the distance from the separatrix.}
  \label{tab:interp-error}
  \renewcommand{\arraystretch}{1.15}
  \begin{tabular*}{\columnwidth}{@{\extracolsep{\fill}}cccc@{}}
    \toprule
    $p - p_{\rm sep}$ & median $\mathcal{M}_\mathcal{A}$ & $\max \mathcal{M}_\mathcal{A}$ & $\max \mathcal{M}_\mathcal{A}$ ($a \leq 0.99$) \\
    \midrule
    all        & $7.0\times10^{-8}$ & $1.0\times10^{-1}$ & $5.7\times10^{-2}$ \\
    $\geq 0.1$ & $7.9\times10^{-9}$ & $2.2\times10^{-2}$ & $2.6\times10^{-3}$ \\
    $\geq 0.5$ & $2.5\times10^{-9}$ & $2.8\times10^{-3}$ & $1.8\times10^{-4}$ \\
    $\geq 1$   & $1.4\times10^{-9}$ & $9.3\times10^{-4}$ & $1.4\times10^{-4}$ \\
    \bottomrule
  \end{tabular*}
\end{table}

\section{Methods for sampling parameter space and validating results}
\label{app:parameter-space-sweep}

\begin{table*}[tbp]
  \centering
  \caption{Parameter bounds and sample counts $N_{\rm expl}$ for the exploratory sweep over the extended mode set $\mathcal{S}_{\rm ext}$. In every region, $\theta \in [1.3, 1.75]$ and $\log_{10}(m_2/M_\odot) \in [1, 2]$. All regions use the same skewing fractions in Eq.~\eqref{eq:beta_skewing_exponent}, with $P = 0.5$: $F = 0.65$ for $a$ and $\log_{10}(m_1/M_\odot)$, $0.75$ for $e_0$, $0.20$ for $\delta p_0$, and $0.50$ (uniform) for $\theta$ and $\log_{10}(m_2/M_\odot)$.}
  \label{tab:parameter_bounds_extended_summary}
  \renewcommand{\arraystretch}{1.15}
  \begin{tabular*}{\textwidth}{@{\extracolsep{\fill}} c c c c c r @{}}
    \toprule
    Region & $a$ & $e_0$ & $\delta p_0$ & $\log_{10}(m_1/M_\odot)$ & $N_{\rm expl}$ \\
    \midrule
    a & $[-0.998, 0.998]$ & $[0, 0.8]$   & $[0.01, 30]$ & $[5.0, 7.5]$ & $495\,000$ \\
    b & $[0.7, 0.998]$    & $[0.4, 0.8]$ & $[0.01, 15]$ & $[6.5, 7.5]$ & $494\,952$ \\
    c & $[0.7, 0.998]$    & $[0.7, 0.8]$ & $[0.01, 15]$ & $[6.5, 7.5]$ & $99\,000$ \\
    d & $[0.9, 0.998]$    & $[0, 0.8]$   & $[0.01, 7]$  & $[6.0, 7.5]$ & $98\,996$ \\
    \midrule
    Total & & & & & $1\,187\,948$ \\
    \bottomrule
  \end{tabular*}
\end{table*}

\begin{table*}[tbp]
  \centering
  \caption{Parameter bounds, skewing fractions $F$ [Eq.~\eqref{eq:beta_skewing_exponent}, with $P = 0.5$], and sample counts for Regions 1--5. In every region, $\theta$ and $\log_{10}(m_2/M_\odot) \in [1, 2]$ are drawn uniformly ($F = 0.5$), and $\log_{10}(m_1/M_\odot)$ is skewed with $F = 0.65$. The skewing fractions apply only to the exploratory samples. The validation samples are drawn uniformly ($F = P$) within the same bounds.}
  \label{tab:parameter_bounds}
  \renewcommand{\arraystretch}{1.15}
  \begin{tabular*}{\textwidth}{@{\extracolsep{\fill}} c cc cc cc c c r r @{}}
    \toprule
    & \multicolumn{2}{c}{$a$} & \multicolumn{2}{c}{$e_0$} & \multicolumn{2}{c}{$\delta p_0$} & $\theta$ & $\log_{10}(m_1/M_\odot)$ & & \\
    \cmidrule(lr){2-3}\cmidrule(lr){4-5}\cmidrule(lr){6-7}
    Region & Range & $F$ & Range & $F$ & Range & $F$ & Range & Range & $N_{\rm expl}$ & $N_{\rm val}$ \\
    \midrule
    1 & $[-0.998, 0.998]$ & 0.65 & $[0, 0.8]$    & 0.65 & $[0.01, 30]$ & 0.35 & $[1.3, 1.85]$ & $[5.0, 7.7]$ & $539\,498$ & $110\,500$ \\
    2 & $[0.9, 0.998]$    & 0.75 & $[0, 0.8]$    & 0.60 & $[0.01, 7]$  & 0.25 & $[1.3, 1.85]$ & $[6.0, 7.7]$ & $152\,997$ & $17\,000$ \\
    3 & $[-0.998, 0.998]$ & 0.60 & $[0.45, 0.8]$ & 0.65 & $[0.01, 15]$ & 0.35 & $[1.3, 1.85]$ & $[6.0, 7.7]$ & $152\,999$ & $17\,000$ \\
    4 & $[0.65, 0.998]$   & 0.65 & $[0.2, 0.8]$  & 0.55 & $[0.01, 15]$ & 0.35 & $[1.3, 1.85]$ & $[6.0, 7.7]$ & $539\,487$ & $110\,500$ \\
    5 & $[-0.998, 0.998]$ & 0.55 & $[0, 0.8]$    & 0.55 & $[0.01, 30]$ & 0.40 & $[0, \pi]$    & $[5.0, 7.7]$ & $990\,000$ & $110\,000$ \\
    \midrule
    Total & & & & & & & & & $2\,374\,981$ & $365\,000$ \\
    \bottomrule
  \end{tabular*}
\end{table*}

To construct the new mode set $\mathcal{S}_\mathrm{new}$ from the extended mode set, $\mathcal{S}_\mathrm{ext}$ (Sec.~\ref{sec:extended-modal-space.exploring-parameter-space}), we first perform a parameter sweep over four regions with bounds and sample counts given in Table~\ref{tab:parameter_bounds_extended_summary}. We then perform a second mode-selection sweep to assess the sufficiency of $\mathcal{S}_\mathrm{new}$ but using a different set of bounds and sample counts given in Table~\ref{tab:parameter_bounds}. We outline the details of the parameter sampling below.
As mentioned in Sec.~\ref{sec:extended-modal-space.exploring-parameter-space}, we make use of two different sets of sampled parameters: \textit{exploratory} and \textit{validation}. The aim of the exploratory samples is to maximize the selected mode content across parameter space as much and as comprehensively as possible to determine a new mode set for FEW. The aim of the validation set is to provide independent samples from a uniform distribution within stated parameter space bounds to assess the performance of the mode set from the exploratory section.

To maximize selected modes, we sample parameter space asymmetrically by breaking up the domain into five separate sampling regions and by sampling from skew-uniform distributions that push random draws toward parameter values that tend to excite the most mode content. The five different regions are given in Table~\ref{tab:parameter_bounds}. The first region considered covers the full intrinsic parameter space described in Table~\ref{tab:global_parameter_bounds}, but focusing on edge-on viewing angles ($\theta \sim \pi/2$). This allows us to sample broadly over parameter space while maximizing the viewing angle, an extrinsic parameter. Region 2 then focuses on high spin, $a \gtrsim 0.9$, with small separations, $\delta p_0 \lesssim 7.0$. These orbits tend to excite more spherical harmonic modes over the parameter samples, as first witnessed in Sec.~\ref{sec:understanding-mode-selection}. Region 3 samples high initial eccentricities, with $e_0 \gtrsim 0.45$, focusing on high $n$-index excitations, while Region 4 samples moderate to high spins ($0.65 \lesssim a \lesssim 0.998$) with appreciable eccentricity ($0.2 \lesssim e_0 \lesssim 0.8$) but skewed toward higher eccentricities and highly prograde spinning systems. For each of Regions 2, 3 and 4 we skew the primary masses to lie between $6.0 \lesssim \log_{10}(m_1 / M_{\odot}) \lesssim 7.7$, which generally aims to maximize the harmonic richness. Finally, Region 5 conservatively samples over the full parameter space of Table~\ref{tab:global_parameter_bounds}, including the full range of viewing angles, $0 \leq \theta \leq \pi$.


In each of these regions, we then transform to a non-uniform distribution using a skewing exponent,
\begin{equation}
\mathcal{V} = x_{\min} + (x_{\max} - x_{\min}) \times \mathcal{U}^{\beta},
\end{equation}
where $\mathcal{U} \in [0, 1]$ is a standard uniform random variable and
\begin{equation}\label{eq:beta_skewing_exponent}
\beta = \frac{\log_{10}(F)}{\log_{10}(P)},
\end{equation}
is defined in terms of the fraction $P$ of the samples that fall within a specified fraction $F$ of the parameter range. For example, choosing $P = 0.5$ and $F = 0.65$ enforces that the first $50\%$ of samples fall within the lower $65\%$ of the parameter range, leaving the remaining half of the samples densely packed into the upper $35\%$ where the mode content is most extreme. We choose a large number of parameter samples to increase our confidence in the obtained mode set at the desired threshold and distance, with parameter bounds, sample counts and skewing exponents for each exploratory region provided in Tables~\ref{tab:parameter_bounds_extended_summary} and~\ref{tab:parameter_bounds}.

On the other hand, the validation samples are drawn from a uniform distribution within each region's parameter bounds. Thus, the number of samples within the validation set that do not meet the sufficiency criteria of Eq.~\eqref{eq:mode_selection_containment} can be approximated by a binomial distribution. Given zero failures across $N_s$ trials, the probability of observing this outcome under a true breach rate $p$ is $(1-p)^{N_s}$. Setting this equal to $1 - \alpha$ and expanding $\ln(1-p) \approx -p$ for $p \ll 1$ yields the upper bound on the breach rate at confidence level $\alpha$,
\begin{equation}\label{eq:breach_rate_zero_failures}
p \le \frac{-\ln(1 - \alpha)}{N_s}.
\end{equation}
Setting $\alpha = 0.95$ recovers the familiar ``$3/N$ rule'' \cite{hanley1983if}. The upper breach rate $p_{\mathrm{upper}, \alpha}$ therefore represents the maximum plausible failure probability of the mode selection, given that zero breaches were observed across all $N_s$ validation trials.

The above equations are valid for zero failures, although we are also interested in cases with non-zero failure rates. This is essential to comprehensively assess the sufficiency of our new mode set across mode-selection thresholds and luminosity distances. When observing $k$ failures out of $N_s$ total validation trials, we use the Clopper-Pearson exact binomial confidence interval \cite{Clopper:1934sws} to set a rigorous upper bound on the breach rate, $p_{\mathrm{upper},\alpha}$, at confidence level $\alpha$,
\begin{equation}\label{eq:clopper-pearson}
p_{\mathrm{upper},\alpha} = \mathrm{BetaQuantile}\Big(\alpha;\, k + 1,\, N - k\Big) ,
\end{equation}
which reduces to Eq.~\eqref{eq:breach_rate_zero_failures} for $k=0$ and $p \ll 1$. Given an upper estimate breach rate $p_{\mathrm{upper}, \alpha}$, we can determine the minimum estimate of the fraction of parameter space covered as $\mathcal{C}_\alpha = 1 - p_{\mathrm{upper},\alpha}$. This establishes a formal method of estimating parameter space coverage for independent, uniformly sampled parameters.

\section{Further results from the parameter-space sweep}
\label{app:further-results}

\begin{figure}[tbp]
  \centering
  \includegraphics[width=0.93\linewidth]{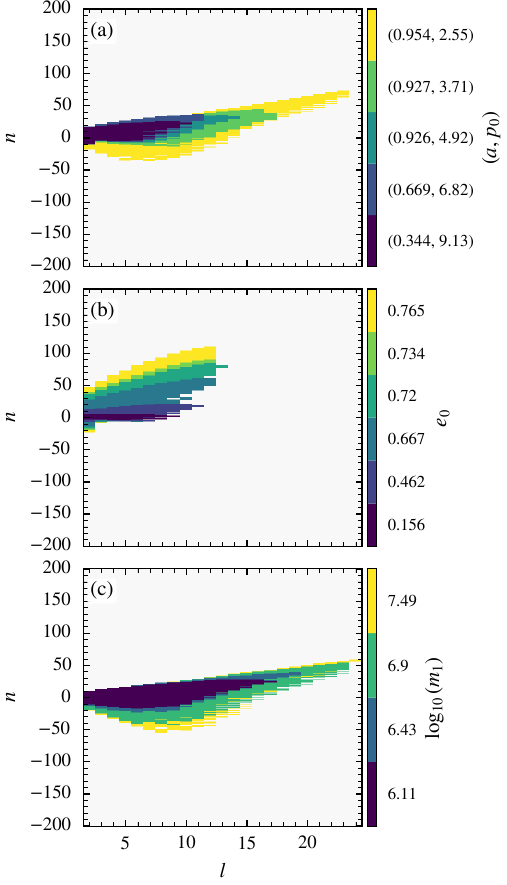}
  \caption{The selected modes for various trajectories. Panel (a) varies $(a, p_0)$ while keeping fixed $(e_0, m_1, m_2)$ = $(0.55, 10^7 M_\odot, 10 M_\odot)$. Panel (b) varies $e_0$ while keeping fixed $(a, p_0, m_1, m_2)$ = $(0.75, 7.0, 10^7 M_\odot, 10 M_\odot)$. Panel (c) varies $m_1$ while keeping fixed $(a, e_0, T_{\rm inspiral}, m_2)$ = $(0.9, 0.45, 0.1 \text{ yr}, 10 M_\odot)$. All trajectories assume $\theta=\pi/2$. }
  \label{fig:occurring_modes_over_varying_param}
\end{figure}

The updated mode set of Fig.~\ref{fig:containment-modes-tall} is the \textit{union} of all excited modes across parameter space; no single parameter combination ever excites all modes simultaneously. Mode excitation grows continuously outward from a central region near $(l,m)\simeq(2,2)$ with $|n|\lesssim 20$, with no isolated islands, and is extremized in particular mode directions as parameters are pushed to their limits. Fig.~\ref{fig:occurring_modes_over_varying_param} illustrates this for representative parameter variations. The highlighted modes for a given color within each panel correspond to a single parameter combination. Increasing or decreasing the parameter combinations to their extremal values results in the selected modes approaching the truncation limits. Over a full parameter sweep, we therefore understand that the union mode set is filled predominantly by extremal combinations, which contribute disproportionately many modes compared to more moderate configurations.

\begin{figure}[tbp]
  \centering
  \includegraphics[width=0.93\columnwidth]{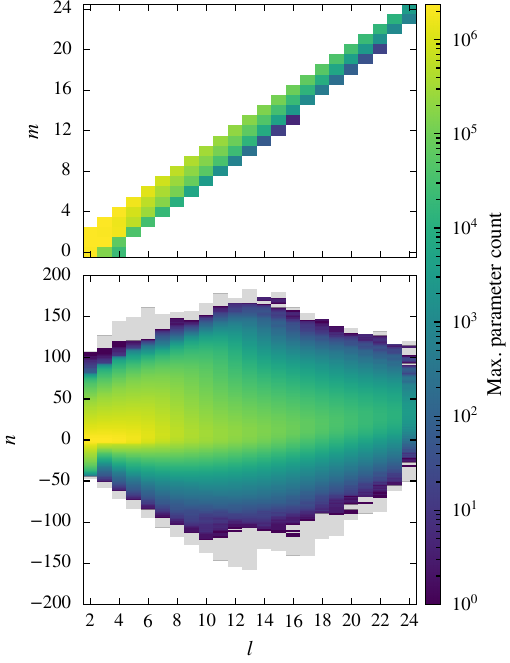}
  \caption{Illustrated here is the parameter count density over mode space, where each of the modes are selected down to $\kappa=10^{-5}$ and $d_L^{\min}=0.25$ Gpc for flat and LISA PSD curves, respectively. These values are extracted from the \textit{exploratory} parameter sweep, which non-uniformly amalgamates different subregions of parameter space to extremize mode content, therefore rendering this plot an illustrative example for intuition. We see, however, that modes closer to the quadrupole occur almost uniformly across all parameter samples, while the edge modes of high $(l,n)$-index values result from a handful of parameter samples.}
  \label{fig:parameter_counts_per_mode}
\end{figure}

This disproportionality is quantified in Fig.~\ref{fig:parameter_counts_per_mode}, which shows the parameter count density over mode space. Modes near the quadrupole occur across nearly all parameter samples, while edge modes at high $(l,n)$ arise from only a handful of configurations. Although this figure draws from the \textit{exploratory} sweep, where sampling was non-uniform, the intuition is still clear. The occurrence rate decays away from the central region with modes near the harmonic truncation values occurring only $\mathcal{O}(10)$ times over the full $N_s\sim\mathcal{O}(10^6)$ sweep. Notably, $\mathcal{O}(10^3)$ parameters still contribute at $l_{\max}=24$, suggesting this truncation index should be extended to fully capture high-mass, high-spin systems.

\begin{figure*}[p]
  \centering
  \includegraphics[width=0.9\textwidth]{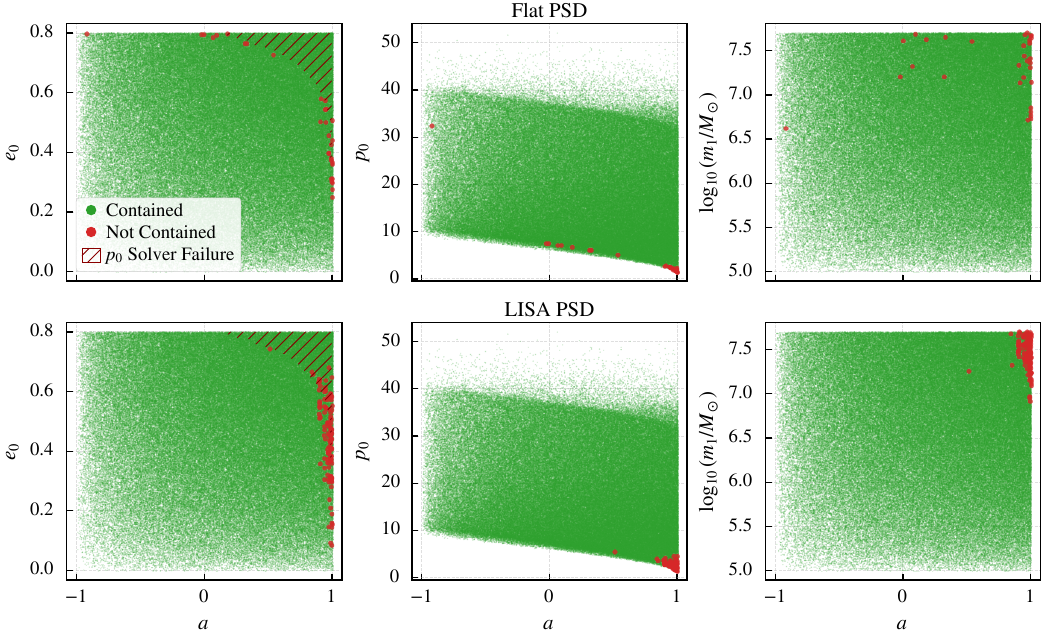}
  \caption{Whether $\mathcal{S}_{\rm new}$ is sufficient for each parameter sample of Region 1 in Table~\ref{tab:parameter_bounds}, under the flat and LISA PSD curve amplitude weighting. Trajectories are included down to a minimum of $T=0.1\,\mathrm{yr}$, except in the hatched region (see Sec.~\ref{sec:limitations.trajectory}), where the trajectory solver does not consistently evaluate down to this $T$ duration. We see that samples for which the new mode set is insufficient are localized to regions of high spin and primary mass, with small initial semi-latus rectum. With the flat PSD weighting, the mode set is insufficient for some low-SNR, high-eccentricity samples, for which it is sufficient with the LISA PSD weighting, since we adjust the mismatch strictness based on the SNR value.}
  \label{fig:parameter_space_containment}
\end{figure*}

The sufficiency results for all Region 1 samples are shown in Fig.~\ref{fig:parameter_space_containment}, consistent with Fig.~\ref{fig:param_coverages}. Insufficient samples cluster at high primary mass, high spin, and small initial semi-latus rectum, with some additional failures at high eccentricity. The LISA PSD results show fewer spurious failures, since the indistinguishability criterion automatically relaxes the mismatch threshold for low-SNR signals.

\section{Mode selection over viewing angle}
\label{app:modal-selections}

\begin{figure}[tbp]
    \centering
    \includegraphics[width=0.93\columnwidth]{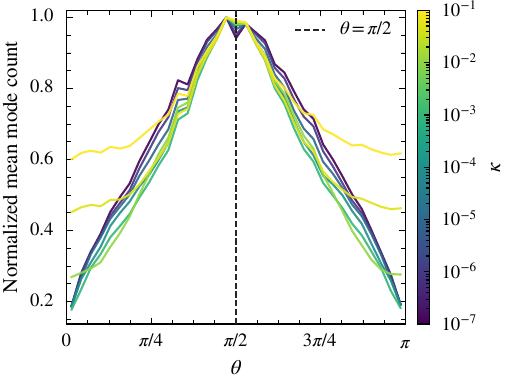}
    \caption{The relative mean number of selected modes as a function of the viewing angle, $\theta$, for all samples in Region 5. We see that the number of selected modes is biased to edge-on systems, since the quadrupolar radiation is least dominant at this angle, allowing higher order modes to flourish in the mode selection. The sharp drop at $\theta = \pi/2$ arises from spherical harmonic values snapping to zero for exactly $\theta=\pi/2$. This justifies focusing on a region around edge-on systems for parameter sweep investigations to extremize mode content, without loss of generality.}
    \label{fig:mode-number-vs-theta}
\end{figure}

The number of selected modes for a given inspiral depends on the polar viewing angle $\theta$ through the spin-weighted spherical harmonic factors multiplying each intrinsic mode amplitude. At face-on orientation ($\theta = 0$), the quadrupole modes dominate the gravitational wave energy budget, suppressing the relative contribution of higher modes and reducing the number selected. At edge-on orientation ($\theta \simeq \pi/2$), the quadrupolar modes are minimized, allowing higher modes to contribute and increasing the total mode count. At $\theta = \pi/2$, the $m=0$ harmonics vanish identically for odd $l$ (e.g., ${}_{-2}Y_{30}$). Near the equator, these harmonics are odd about $\theta = \pi/2$, so their power is suppressed by $\cos^2\theta$. This produces a slight dip in the mode count at edge-on inclination. The $m \leftrightarrow -m$ symmetry ensures that this pattern is symmetric about $\theta = \pi/2$. This viewing-angle dependence introduces a systematic bias toward higher mode counts for near-edge-on systems. Fig.~\ref{fig:mode-number-vs-theta} shows the mean number of included modes as a function of $\theta$, averaged over all parameter samples in Region 5 (Table~\ref{tab:parameter_bounds}) and normalized by the maximum at each threshold. The curves confirm a steady rise toward $\theta \sim \pi/2$, but with a dip at $\theta \simeq \pi/2$ where the odd-$l$, $m=0$ modes are suppressed and, thus, omitted during mode selection. While the mode count is primarily determined by the intrinsic system parameters rather than $\theta$ alone, especially at strict thresholds, this systematic extrinsic dependence justifies restricting parameter search regions to near-edge-on viewing angles when seeking to extremize mode content.

\section{Relative mode strength with LISA power spectral density weighting}
\label{app:relative-mode-strength}

\begin{figure}[tbp]
    \centering
    \includegraphics[width=0.93\columnwidth]{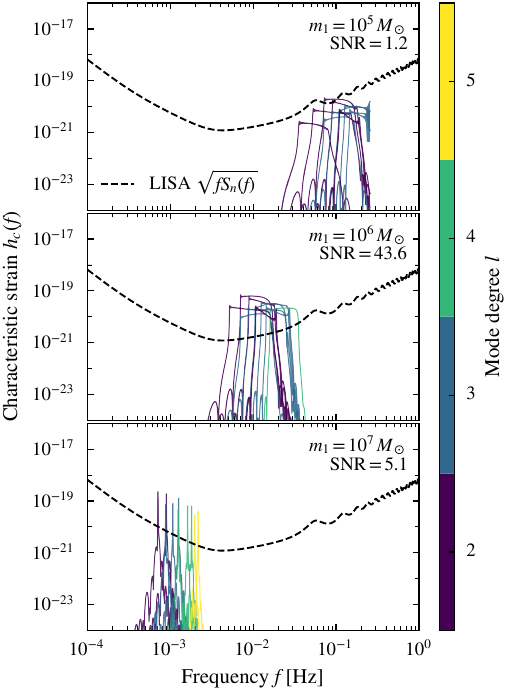}
    \caption{The waveforms for each of the top ten selected modes for a given parameter combination are plotted in the frequency domain along with the LISA sensitivity curve, over varying primary mass. The parameters are held fixed at $(a, p_0, e_0, m_2)=(0.95, 4.0, 0.2, 30 M_\odot)$ and extrinsic and angular parameters $(d_L, \theta, \phi, \Phi_{\phi,0}, \Phi_{\theta,0}, \Phi_{r,0}) = (1\,\mathrm{Gpc}, \pi/2, 1.31, \pi/3, 0, 0)$, with $m_1 = 10^5$, $10^6$, and $10^7 M_\odot$ across the panels. Increasing primary mass leads to decreasing mode frequencies. Since the LISA PSD curve is colored, the quadrupole is more suppressed compared to high order harmonic modes for high primary masses, leading to enhanced spherical harmonic inclusion as compared to lower mass or flat PSD cases. We also observe a variation in the SNR value as a function of the primary mass, due to the varying sensitivity curve values. }
    \label{fig:mode_waves_m1}
\end{figure}

\begin{figure}[tbp]
    \centering
    \includegraphics[width=0.93\columnwidth]{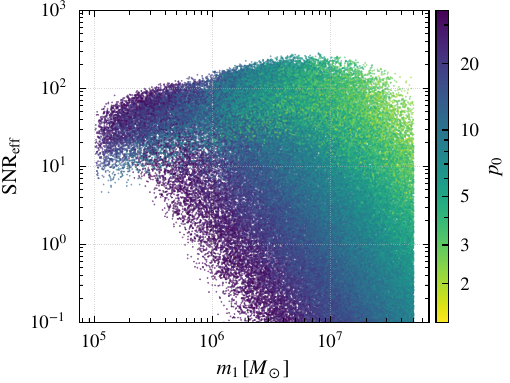}
    \caption{The effective SNR values from the parameter space sweep are scattered against the primary mass values, $m_1$, colored by the initial semi-latus rectum, $p_0$. We assume a luminosity distance of $d_L = 1 \text{ Gpc}$ and take $\theta \simeq \pi/2$ with $p_0 \lesssim 35$. There is a clear trend of increasing maximal SNR as the primary mass is increased, until a peak around $m_1 \simeq 10^7 M_{\odot}$, at which point the maximal values decrease sharply. This is attributed to the non-uniform LISA PSD. As the primary mass increases, the mode frequencies first move down into the sensitive band and then to lower frequencies, where the noise is larger. }
    \label{fig:snr_vs_m1}
\end{figure}

The instantaneous frequency of each mode is set by $2\pi f_{mkn} = m\dot{\Phi}_\phi + k\dot{\Phi}_\theta + n\dot{\Phi}_r$, where the fundamental frequencies scale inversely with the primary mass. For high-mass systems, $m_1 \gtrsim 10^7\,M_\odot$, mode frequencies shift past the LISA sensitivity bucket into the negative-slope regime of the PSD. Since lower-$|m|$ modes (equivalently low $l$ along $l\simeq|m|$) are excited at lower frequencies than their higher-$l$ counterparts, the quadrupole is suppressed more than the higher-order harmonics, which are therefore selected preferentially by the mode-selection algorithm. Fig.~\ref{fig:mode_waves_m1} illustrates this for a fixed set of orbital parameters at varying primary mass, with modes colored by $l$-index. At low primary mass the signal falls below the sensitivity curve, with quadrupolar modes surviving most readily. Around $m_1 \simeq 10^6\,M_\odot$, mode frequencies sit within the broad LISA bucket and the selection is approximately equivalent to a flat PSD. At higher masses, the differential PSD suppression enhances the relative contribution of higher-$l$ modes, leading to richer detectable spherical harmonic structure. The effective SNR versus primary mass is shown in Fig.~\ref{fig:snr_vs_m1} (colored by PSD contribution), mirroring the behavior discussed in Sec.~\ref{sec:results.restricted.primary_mass}.

\bibliography{references}
\end{document}